\documentclass[aps,prl,reprint,superscriptaddress,preprintnumbers,nofootinbib,amsmath,amssymb,longbibliography]{revtex4-2}
\pdfoutput=1
\usepackage{bbold}
\usepackage[breaklinks=true,colorlinks=true
,urlcolor=blue
,anchorcolor=blue
,citecolor=blue
,filecolor=blue
,linkcolor=blue
,menucolor=blue
,pagecolor=blue
,linktocpage=true
,pdfproducer=medialab
,pdfa=true
]{hyperref}
\usepackage{graphicx,hyperref,color}
\usepackage{color}
\usepackage[dvipsnames,svgnames]{xcolor}
\usepackage{graphicx}
\usepackage{dcolumn}
\usepackage{bm}
\usepackage{bbm}
\usepackage{mathtools}
\usepackage{amsmath,braket}
\usepackage{amssymb,physics}
\usepackage{float}

\usepackage{tikz}
\usepackage{circuitikz}
\usetikzlibrary{shapes.geometric}
\usetikzlibrary{3d,calc}
\usepackage{pgfplots}
\pgfplotsset{compat=1.17}

\usetikzlibrary{decorations.pathreplacing}
\usetikzlibrary{decorations.markings}
\tikzset{snake it/.style={decorate, decoration=snake}}

\def\frac#1#2{{#1\over #2}}

\def\s{\sqrt}

\def\Re{{\rm Re}}

\def\be{\begin{equation}}
\def\ee{\end{equation}}
\def\ba{\begin{eqnarray}}
\def\ea{\end{eqnarray}}

\def\ap{\alpha}

\def\ddd{\cdot\cdot\cdot}
\def\no{\nonumber \\}

\def\la{\langle}
\def\lb{\rangle}

\DeclareMathOperator{\Log}{Log}

\DeclareMathOperator{\supp}{supp}
\DeclareMathOperator{\AGM}{AGM}

\newcommand{\psum}{\sideset{}{'}\sum}

\usepackage{pgffor}
\foreach \x in {A,B,...,Z,a,b,...,z}{
    \expandafter\xdef\csname cal\x\endcsname{\noexpand\mathcal{\x}}
    \expandafter\xdef\csname scr\x\endcsname{\noexpand\mathscr{\x}}
    \expandafter\xdef\csname bb\x\endcsname{\noexpand\mathbb{\x}}
    \expandafter\xdef\csname rm\x\endcsname{\noexpand\mathrm{\x}}
    \expandafter\xdef\csname it\x\endcsname{\noexpand\mathit{\x}}
    \expandafter\xdef\csname bf\x\endcsname{\noexpand\mathbf{\x}}
    \expandafter\xdef\csname sf\x\endcsname{\noexpand\mathsf{\x}}
    \expandafter\xdef\csname tt\x\endcsname{\noexpand\mathtt{\x}}
    \expandafter\xdef\csname fr\x\endcsname{\noexpand\mathfrak{\x}}
    \expandafter\xdef\csname bm\x\endcsname{\noexpand\bm{\x}}
}

\allowdisplaybreaks[4]

\usepackage{amsthm}

\newtheorem{theorem}{Theorem}[section]
\newtheorem{proposition}[theorem]{Proposition}
\newtheorem{lemma}[theorem]{Lemma}

\begin{document}
\preprint{YITP-26-194}
\title{{\large Complex Nature of Time-like Entanglement Entropy}}

\author{Shu Ichikawa}
\affiliation{Center for Gravitational Physics and Quantum Information, Yukawa Institute for Theoretical Physics, Kyoto University, Kitashirakawa Oiwakecho, Sakyo-ku, Kyoto 606-8502, Japan}

\author{Tadashi Takayanagi}
\affiliation{Center for Gravitational Physics and Quantum Information, Yukawa Institute for Theoretical Physics, Kyoto University, Kitashirakawa Oiwakecho, Sakyo-ku, Kyoto 606-8502, Japan}
\affiliation{Inamori Research Institute for Science, 620 Suiginya-cho, Shimogyo-ku, Kyoto 600-8411, Japan}

\author{Seiya Tanaka}
\affiliation{Center for Gravitational Physics and Quantum Information, Yukawa Institute for Theoretical Physics, Kyoto University, Kitashirakawa Oiwakecho, Sakyo-ku, Kyoto 606-8502, Japan}

\author{Kenya Tasuki}
\affiliation{Center for Gravitational Physics and Quantum Information, Yukawa Institute for Theoretical Physics, Kyoto University, Kitashirakawa Oiwakecho, Sakyo-ku, Kyoto 606-8502, Japan}


\begin{abstract}
We clarify the quantum-information-theoretic meaning of the complex-valued time-like entanglement entropy (TEE). For a subsystem $A$ at two times related by a unitary evolution, we prove that the imaginary part of TEE is bounded by the geometric mean of the initial and final entanglement negativities. This bound is saturated when the unitary is local, implying that the imaginary part of TEE measures causal influence in the presence of quantum entanglement between $A$ and its complement $B$. Local quenches in the 2d free scalar CFT reproduce this behavior via a quasiparticle picture.
\end{abstract}

\maketitle




{\bf 1. Introduction} 

Recently, a time-like extension of entanglement entropy has been proposed in 
\cite{Doi:2022iyj,Doi:2023zaf} (see also earlier works 
\cite{Banuls:2009jmn,Muller-Hermes:2012irk,Fitzsimons:2013gga,
Fullwood:2022rjd,Parzygnat:2022ldx,Parzygnat:2022pax} on similar quantities). The entanglement entropy in quantum many-body systems is defined as the von-Neumann entropy $S_A=-\mbox{Tr}[\rho_A\log\rho_A]$ of a reduced density matrix $\rho_A$, where $A$ is a spatial subregion on a certain time slice. The time-like entanglement entropy (TEE) generalizes this by choosing $A$ to consist of regions which can have causal influences. The simplest examples include the case where $A$ is a time-like interval \cite{Doi:2022iyj,Doi:2023zaf} and the case of double intervals which are time-like separated \cite{Kawamoto:2025oko,Milekhin:2025ycm,Harper:2025lav}. In general, the corresponding reduced density matrix $\rho_A$ becomes non-Hermitian when there are causal influences in $A$ and thus the entropy $S_A$ gets complex valued. This falls into the class of pseudo-entropy \cite{Nakata:2021ubr,Mollabashi:2020yie,Mollabashi:2021xsd} and we can properly call $\rho_A$  a generalized density matrix.

The holographic duality argues that a $d+1$ dimensional gravitational theory becomes equivalent to a $d$ dimensional quantum many-body system without gravity \cite{tHooft:1993dmi,Susskind:1994vu}. The most well-studied example of holography 
is the AdS/CFT correspondence \cite{Maldacena:1997re} between a gravity on $d+1$ dimensional anti de-Sitter space (AdS) and a $d$ dimensional conformal field theory (CFT). In the AdS/CFT, the holographic formula of entanglement entropy $S_A$ is given by the area of extremal surface which surrounds the subregion $A$ of the dual CFT situated at the asymptotic boundary of the AdS bulk~\cite{Ryu:2006bv,Ryu:2006ef}. This implies that the space coordinate emerges from the quantum entanglement \cite{Swingle:2009bg,VanRaamsdonk:2010pw}. Since in relativity we treat the space and time equally, we expect that the time coordinate may emerge from some quantum information theoretic idea. This was one of the main motivations to consider the TEE. Indeed, in a simple setup, the imaginary part of TEE turns out to be equal to the length of time-like geodesic \cite{Doi:2022iyj,Doi:2023zaf,Narayan:2022afv}. Moreover the imaginary part represents the traversability of AdS wormhole \cite{Kawamoto:2025oko,Harper:2025lav}. Refer to e.g.\cite{Foligno:2023dih,Narayan:2023ebn,Chu:2023zah,Grieninger:2023knz,Guo:2024lrr,Afrasiar:2024lsi,Heller:2024whi,Xu:2024yvf,Afrasiar:2024ldn,Chu:2025sjv,Nunez:2025gxq,Giataganas:2025div,Nunez:2025ppd,Heller:2025kvp,Guo:2025dtq,Fujiki:2025rtx,Li:2025tud,Bohra:2025mhb,Dulac:2025owj,Anastasiou:2025rvz,Das:2025fcd,Liu:2025ctb,Das:2026ifj,Anastasiou:2026bbf,Guo:2026qsc,Wang:2026kmr} for further progress in time-like entanglement entropy.

In spite of the geometric insights via the holography, we still do not well understand the meaning of the complex values of TEE from the theoretical viewpoint of quantum information and quantum many-body systems. Nevertheless, refer also to \cite{Caputa:2024gve,Xu:2024yvf,Misumi:2026jha,Saha:2026vin,Misumi:2026bfk} for recent progress on the property of the imaginary part of pseudo entropy. The main purpose of this paper is to give a quantitative interpretation of TEE in simple models by relating this to a quantum information theoretic characterization of causal influences.


{\bf 2. Basic model of TEE}

\begin{figure}[t]
    \centering
    \includegraphics[width=6cm]{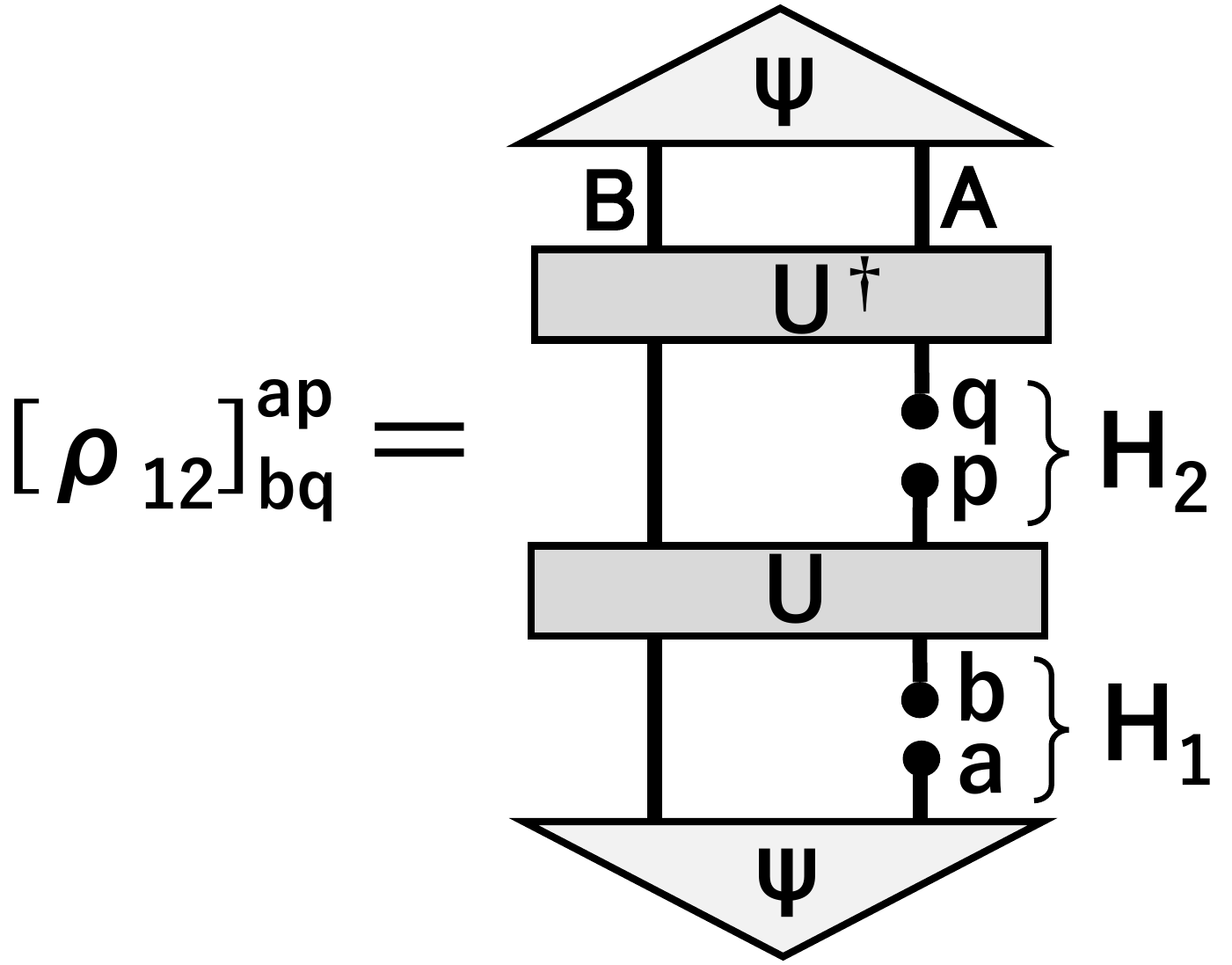}
    \caption{A sketch of generalized density matrix for the time-like entanglement for the quantum system described by the initial state $|\psi\lb$ and the unitary time evolution $U$. The total Hilbert space is factorized into $A$ and $B$.}
    \label{fig:qubitTEEU}
\end{figure}

The simplest setup where the time-like entanglement shows up is the model sketched in Fig.~\ref{fig:qubitTEEU}. We describe the quantum state of the total system $AB$ by $|\psi\lb=\sum_{a,\ap}\psi_{a\ap}|a\lb_A|\ap\lb_B$, and the time evolution by the unitary $U$. For the subsystem $A$, we define the Hilbert spaces ${\cal H}_1$ and ${\cal H}_2$, before and after the unitary evolution, respectively.

The generalized density matrix $\rho_{12}$ is given by 
\ba
[\rho_{12}]^{ap}_{bq}=\sum_{\ap,\beta}(\psi^*U^\dagger)_{q\beta}U_{p\beta,b\ap}\psi_{a\ap}.  \label{rhoot}
\ea
We can define the reduced generalized density matrix as 
\ba
&& [\rho_1]^a_b=\sum_{\ap,\beta,p}(\psi^*U^\dagger)_{p\beta}U_{p\beta,b\ap}\psi_{a\ap}
=\sum_{\ap}\psi^*_{b\ap}\psi_{a\ap}, \no
&&  [\rho_2]^p_q=\sum_{\beta}(\psi^*U^\dagger)_{q\beta}(U\psi)_{p\beta}.
\ea

We introduce $S_{i}=-\mbox{Tr}[\rho_{i}\log\rho_{i}]$ for $i=1,2,12$. It is clear that $S_1$ and $S_2$ are the entanglement entropy between $A$ and $B$ for $|\psi\lb$ and $U|\psi\lb$, respectively. For the reduced density matrix $\rho^\psi_A\equiv\mbox{Tr}_B|\psi\lb\la\psi|$ for the initial state $|\psi\lb$, it is useful to introduce the $n$-th Renyi entanglement entropy $S^{(n)\psi}_A$ by
\ba
S^{(n)\psi}_A=\frac{1}{1-n}\log\mbox{Tr}[(\rho^\psi_A)^n].
\ea
The entanglement entropy $S^\psi_A=-\mbox{Tr}\rho^\psi_A\log \rho^\psi_A$ is its $n\to 1$ limit and we have $S_1=S^\psi_A$ by definition. Similarly we have 
$S_2=S^{U\psi}_A$.

On the other hand, $S_{12}$ is the time-like entanglement entropy because ${\cal H}_1$ and ${\cal H}_2$ have the causal influence mutually. As $\rho_{12}$ is not Hermitian (\ref{rhoot}), $S_{12}$ is classified as the pseudo-entropy and takes complex values in general. When we take the logarithm in $S_{12}=-\mbox{Tr}[\rho_{12}\log\rho_{12}]=-\sum_{k}\nu_k\log\nu_k$, where $\nu_k$ are eigenvalues of $\rho_{12}$, we choose the principal value $-\pi<\mbox{Im}\log\nu_k\leq \pi$.

First consider the case where $U$ is local, i.e. $U=U_A\otimes U_B$. Then we clearly have 
$S_1=S_2=S^\psi_A$. Moreover we find (see also \cite{Guo:2025dtq}):
\begin{equation}
    \begin{aligned}
        \text{For odd $n$:} &\qquad \Tr[(\rho_{12})^n] = \mbox{Tr}[\rho_A^n],\\
        \text{For even $n$:} &\qquad \Tr[(\rho_{12})^n] = (\mbox{Tr}[(\rho_A)^{n/2}])^2.
    \end{aligned}
\end{equation}
Since we can show
\ba
&& \mbox{Tr}[(\rho_{12})^n]\no
&&=\mbox{Tr}[(\rho_\psi)^n]+\frac{1+(-1)^n}{2}\left(
\left(\mbox{Tr}[(\rho_\psi)^{\frac{n}{2}}]\right)^2-\mbox{Tr}[(\rho_A)^n]\right),\nonumber
\ea
we obtain the TEE by taking the derivative w.r.t $n$ and take the limit $n\to 1$:
\ba
S_{12}=S^{\psi}_A+\pi i N_\psi,
\ea
where $N_\psi$ is the negativity \cite{Zyczkowski:1998,Vidal:2002} for pure states
\ba
N_\psi=\frac{e^{S^{\left(1/2\right)\psi}_{A}}-1}{2}=\frac{1}{2}\left(\left(\mbox{Tr}\s{\rho_\psi}\right)^2-1\right).
\label{eq:negativity}
\ea
This quantity coincides with half of the concurrence in two-qubit systems.

It is intriguing that though the real part is given by the standard von-Neumann entropy, the imaginary part is another quantum information-theoretic quantity which measures the quantum entanglement. In this local case $U=U_A\otimes U_B$, the causal influence between ${\cal H}_1$ and ${\cal H}_2$ is expected to be strongest as no information propagates from $A$ to $B$ by the unitary, whose implication for the TEE will be analyzed later.

Next we consider the opposite case where $U$ is the SWAP operation which simply exchanges $A$ with $B$. For this we assume the Hilbert space of $A$ is identical to that of $B$. In this case we have 
\ba
 [\rho_{12}]^{ap}_{bq}=\psi^*_{bq}\psi_{ap}.  \label{qqqw}
\ea
This expression (\ref{qqqw}) shows that $\rho_{12}$ is the original density matrix for the pure state $|\psi\lb\la\psi|$.
Thus we immediately find 
\ba
S_{12}=0, \ \ \ \ \ S_1=S_2=S^{\psi}_A.  \label{SWAPS}
\ea
This vanishing of $S_{12}$ is because the system described by combining ${\cal H}_1$ and ${\cal H}_2$
essentially includes both $A$ and $B$ for the state $|\psi\lb_{AB}$ and thus there is no entanglement between $12$ and its complement. In other words, the unitary $U$ maximally reduces the causal influence between ${\cal H}_1$ and  ${\cal H}_2$. On the other hand, each of $\rho_1$ and  $\rho_2$ only includes $A$ and $B$, respectively and thus $S_1$ and $S_2$ can detect the entanglement of the state $|\psi\lb$. 

For more general $U$, the TEE $S_{12}$ takes complex values. Interestingly, we obtain the upper bound of the imaginary part of $S(\rho_{12})$
\ba
|\mbox{Im}[S(\rho_{12})]|\leq \pi\sqrt{N_{\psi} N_{U\psi}}.
\label{eq:ImS_upperbound}
\ea
For mixed states, considering the purifications yields the same inequality~\eqref{eq:ImS_upperbound} with negativity~\eqref{eq:negativity} for the purified state (different from conventional negativities for mixed states).

For two-qubit states, each pure-state negativity is at most $1/2$, so
\ba
|\mbox{Im}[S(\rho_{12})]|\leq \frac{\pi}{2}.
\ea
These show that the imaginary part estimates how much $U$ keeps the time-like correlations between ${\cal H}_1$ and ${\cal H}_2$.

One can also prove an analogous bound for the time-like negativity of a generalized density matrix,
\begin{equation}
    0 \leq N(\rho_{12}) \coloneqq \frac{\sum_i|\nu_i|-1}{2} \leq \sqrt{N_\psi N_{U\psi}},
    \label{eq:N12_upperbound}
\end{equation}
where $\nu_i$ are the eigenvalues of $\rho_{12}$.

\textit{Proof sketch of Eqs.~\eqref{eq:ImS_upperbound} and \eqref{eq:N12_upperbound}.}
In independent Schmidt bases, write $\ket{\psi}=\sum_a\psi_a\ket{aa}$ and $\ket{\phi}=U\ket{\psi}=\sum_p\phi_p\ket{pp}$ with $\psi_a,\phi_p\geq0$.
The negativities are $N_1=N_\psi=\sum_{a<b}\psi_a\psi_b$ and $N_2=N_{U\psi}=\sum_{p<q}\phi_p\phi_q$, with geometric mean $g\coloneqq\sqrt{N_1N_2}$.
The generalized density matrix has entries $[\rho_{12}]^{ap}_{bq}=\phi_qU_{pq, ba}\psi_a$.

On the product support $\supp\rho_1\otimes\supp\rho_2$, define the balanced matrix
\begin{equation}
    [\widetilde{\rho_{12}}]^{ap}_{bq} = \sqrt{\psi_a\psi_b\phi_p\phi_q} U_{pq, ba}.
\end{equation}
Summing over $a=b$ and using $U\ket{\psi}=\ket{\phi}$ gives 
\begin{equation}
    [\Tr_1\widetilde{\rho_{12}}]_q^p = \sqrt{\phi_p\phi_q} \mel{pq}{U}{\psi} = \sqrt{\phi_p\phi_q} \braket{pq}{\phi}  = \phi_p^2 \delta_{pq},
\end{equation}
and similarly $[\Tr_2\widetilde{\rho_{12}}]_b^a = \psi_a^2 \delta_{ab}$, yielding $\Tr_1\widetilde{\rho_{12}}=\rho_2$, $\Tr_2\widetilde{\rho_{12}}=\rho_1$ and $\Tr\widetilde{\rho_{12}}=1$.
For the support projectors $\Pi_i$ and $\Pi\coloneqq\Pi_1\otimes\Pi_2$, the vanishing rows and columns give $\rho_{12}=(\Pi_1\otimes I)\rho_{12}(I\otimes\Pi_2)$ and
\begin{equation}
    \Pi\rho_{12}\Pi=(\rho_1^{1/4}\otimes\rho_2^{-1/4})\widetilde{\rho_{12}}(\rho_1^{-1/4}\otimes\rho_2^{1/4}).
\end{equation}
Sylvester's determinant identity yields
\begin{equation}
    \det(I-\zeta\rho_{12}) = \det(I-\zeta\Pi\rho_{12}\Pi) = \det(I-\zeta\widetilde{\rho_{12}}),
\end{equation}
so $\rho_{12}$ and $\widetilde{\rho_{12}}$ share the same nonzero eigenvalues, giving $S(\rho_{12})= S(\widetilde{\rho_{12}})$ and $N(\rho_{12}) = N(\widetilde{\rho_{12}})$.
If $g=0$, at least one marginal has rank one, so $\widetilde{\rho_{12}}$ coincides with the other marginal and $\Im S(\rho_{12}) = N(\rho_{12}) = 0$.

Now assume $g>0$.
For any square matrix $X$ and a positive definite $R$ of the same size, define the generalized relative entropy~\cite{Lindblad:1973vpc}
\begin{equation}
    D(X \Vert R) \coloneqq - S(X) - \Tr(X\log{R}) - \Tr(X-R).
\end{equation}
In an orthonormal eigenbasis of $R$ with eigenvalues $r_\mu$, set
\begin{equation}
    F_R^{\AGM}(X) \coloneqq \sum_{\mu,\nu} \frac{\abs{X_{\mu\nu}}^2}{\AGM(r_\mu,r_\nu)},
\end{equation}
where $\AGM$ denotes the arithmetic-geometric mean.
For $\Tr X=1$ and any $R>0$, Lemma~II.1 in Supplemental Material and the inequality $\sum_j \abs{\nu_j(X)} \leq \norm{X}_1$ give
\begin{equation}
    4\max(\abs{\Im D(X \Vert R)}/\pi, N(X)) \leq F_R^{\AGM}(X-R).
    \label{eq:norm_upperbound}
\end{equation}

Choose $X=\widetilde{\rho_{12}}$ and the product reference $R=R_1\otimes R_2/(1+2g)$ on $\supp\rho_1\otimes\supp\rho_2$, with
\begin{equation}
    R_i = \rho_i + \frac{g}{N_i} [(\Tr \sqrt{\rho_i}) \sqrt{\rho_i} - \rho_i],
\end{equation}
which satisfies $R_i>0$ (hence $R>0$) and $\Tr R_i=\Tr R=1+2g$.
The product structure of $R$ and the marginal identities imply
\begin{equation}
    \begin{aligned}
        &\Im\Tr(\widetilde{\rho_{12}}\log R)\\
        &\quad = \Im \Tr [\widetilde{\rho_{12}} (\log{R_1} \otimes I_2 + I_1 \otimes \log{R_2})]\\
        &\quad = \left[ \Im \Tr (\rho_1 \log{R_1}) + \Im \Tr (\rho_2 \log{R_2}) \right] = 0,
    \end{aligned}
    \label{eq:ImTrtilderhologR}
\end{equation}
and hence
\begin{equation}
    \Im D(\widetilde{\rho_{12}} \Vert R) = - \Im S(\widetilde{\rho_{12}}) = - \Im S(\rho_{12}).
    \label{eq:re_to_ImS}
\end{equation}
Then Lemma~II.2 in Supplemental Material yields
\begin{equation}
    F_R^{\AGM}(\widetilde{\rho_{12}} - R) \leq 4g.
\end{equation}
Combining this with Eqs.~\eqref{eq:norm_upperbound} and \eqref{eq:re_to_ImS}, we obtain
\begin{equation}
    4\max(\abs{\Im S(\rho_{12})}/\pi, N(\rho_{12})) \leq 4g = 4\sqrt{N_1N_2}.
\end{equation}
This proves both Eqs.~\eqref{eq:ImS_upperbound} and \eqref{eq:N12_upperbound}.
\hfill$\blacksquare$

For a full proof and details, see Supplemental Material.
For $g>0$, the imaginary-TEE bound is saturated if and only if the time-like negativity bound is saturated and the spectrum of $\rho_{12}$ is real.
The condition is equivalent to $(\rho_{12})^2 = \rho_1\otimes\rho_2$ on the full space, i.e., the generalized density matrix is a square root of the tensor product of the reduced density matrices.
In terms of time evolution, it is sufficient that the restriction of $U$ to the product of Schmidt supports factorizes as a product of local isometries.

{\bf 3. TEE for local quenches in 2d scalar CFT}

To study how the time-like entanglement entropy propagates in quantum field theories, we would like to analyze the local operator quenches in a two-dimensional (2d) free massless scalar CFT. For the ordinary entanglement entropy, this was formulated in 
\cite{Nozaki:2014hna,Nozaki:2014uaa} and was extended to the 2d rational CFTs in \cite{He:2014mwa}. The gravity dual of the local operator quench was given in \cite{Nozaki:2013wia}, which was reproduced in  
\cite{Asplund:2014coa} by holographic CFT calculations.
Below we consider the analysis introduced in \cite{He:2014mwa}. Though the TEE for local quenches was performed in \cite{Liu:2025ctb} in this setup and in  \cite{Bernamonti:2026pxo} for holographic CFTs with a quasiparticle picture, here we will discuss the behavior of TEE in order to compare it with our previous observation on the time-like entanglement entropy and to clarify the quasiparticle interpretation in terms of travelling qubits.

Consider a two-dimensional CFT on $\mathbb{R}^2$ with complex coordinates
$(w,\bar w)=(x+i\tau,\;x-i\tau)$, where $x$ is the space and $\tau$ the
Euclidean time. Let $\mathcal{O}$ be a primary operator whose chiral and anti-chiral conformal dimensions are both $h$. Then we insert the primary $\mathcal{O}$ at $x=-l$ and evolve it in real time from $0$ to
$t$ with the CFT Hamiltonian $H$. 
The density matrix reads 
\begin{align}
  \rho(t)
  &= \mathcal{N}\, e^{-iHt}e^{-\epsilon H}\,\mathcal{O}(-l)\ket{0}\bra{0}
     \mathcal{O}^\dagger(-l)\,e^{-\epsilon H}e^{iHt} \nonumber\\
  &= \mathcal{N}\,\mathcal{O}(w_2,\bar w_2)\ket{0}\bra{0}
     \mathcal{O}^\dagger(w_1,\bar w_1),
  \label{eq:rho-t}
\end{align}
where $\epsilon>0$ is a UV regulator and $\mathcal{N}$ is fixed by
$\mathrm{Tr}\,\rho(t)=1$.
In the complex plane the operators are inserted at 
$(w_1,\bar{w}_1)$ and $(w_2,\bar{w}_2)$, where
\begin{align}
  w_{1} &= -i(it-\epsilon)-l, &
  w_{2} &= -i(it+\epsilon)-l, \\
  \bar w_{1} &= i(it-\epsilon)-l, &
  \bar w_{2} &= i(it+\epsilon)-l.
\end{align}
As is standard, we regard $\epsilon\pm it$ as a real number until the end of the calculation.

First we consider the standard case where the subsystem $A$ is a space-like interval $A=\{\,0\le x\le L,\ \tau=0\,\}$. We focus on the excess of the ($n$-th) Renyi entanglement entropy
$\Delta S_A^{(n)}=S_A^{(n)}[\rho(t)]-S_A^{(n)}[\rho_{0}]$, where $S_A^{(n)}[\rho_{0}]$ is the entropy for the vacuum state. This quantity is free from the logarithmic UV divergence \cite{Holzhey:1994we,Calabrese:2004eu} in 2d CFTs.
In the replica method, $\Delta S_A^{(n)}$ can be expressed as \cite{Nozaki:2014uaa}:
\begin{align}
  \Delta S_A^{(n)}
  \! =\!\frac{1}{1-n}\Big[\!
    \log\big\langle
      \mathcal{O}^\dagger_1\,\mathcal{O}_2\cdots
      \mathcal{O}_{2n}
    \big\rangle_{\Sigma_n}\!-\!n\log\big\langle
      \mathcal{O}^\dagger_1\,\mathcal{O}_2
    \big\rangle_{\Sigma_1}
  \!\Big],
  \label{eq:replica-formula}
\end{align}
where we introduced $\mathcal{O}_i= \mathcal{O}(w_i,\bar w_i)$ for 
$i=1,2,\ddd,2n$. Here $(w_{2k+1},w_{2k+2})$ for $k=1,\dots,n-1$ are the copies of $(w_1,w_2)$ on
the $k$-th sheet, and $\Sigma_n$ is the Riemann surface obtained by gluing $n$ complex planes along $A$.

For $n=2$, the conformal map 
\begin{equation}
  \frac{w}{w-L}=z^{2},\quad \frac{\bar{w}}{\bar{w}-L}=\bar z^{2}
\end{equation}
sends $\Sigma_2$ to $\Sigma_1=\mathbb{C}$. We have $z_3=-z_1$ and $z_4=-z_2$ (and likewise for $\bar z_i$).
This leads to the following expression of the excess:
\begin{equation}
  \Delta S_A^{(2)}
  = -\log\Big[\,|z|^{4h}\,|1-z|^{4h}\,G(z,\bar z)\Big],
  \label{eq:S2-G}
\end{equation}
where $G(z,\bar z)$ is defined by the four point function
\ba
 && \big\langle
    \mathcal{O}^\dagger(z_1,\bar z_1)\,\mathcal{O}(z_2,\bar z_2)\,
    \mathcal{O}^\dagger(z_3,\bar z_3)\,\mathcal{O}(z_4,\bar z_4)
  \big\rangle_{\Sigma_1}\no
&&  = |z_{13}z_{24}|^{-4h}\,G(z,\bar z),
  \qquad
  z\equiv\frac{z_{12}z_{34}}{z_{13}z_{24}}.
  \label{eq:G-def}
\ea
where $z_{ij}=z_i-z_j$. In 2d rational CFTs, we find
\be
\Delta S^{(2)}_A\simeq 
 \begin{cases}
   0  & \mbox{when}\  (z,\bar{z})=(0,0)\ \mbox{or}\ (1,1),\\
    \log d_{\mathcal{O}} &
    \mbox{when}\  (z,\bar{z})= (0,1)\ \mbox{or}\ (1,0),
  \end{cases}  \label{growthr}
\ee
where $d_{\mathcal{O}}$ is the quantum dimension. Note that this result (\ref{growthr}) should be the same for any $n$ of the Renyi entropy growth $\Delta S^{(n)}_A= \Delta S^{(2)}_A$ as derived in \cite{He:2014mwa}.

For example, in the free scalar CFT, if we choose a $h=\frac{1}{8}$ primary 
\begin{equation}
  \mathcal{O}=\frac{1}{\sqrt{2}}\big(e^{\frac{i}{2}\phi}+e^{-\frac{i}{2}\phi}\big),
  \label{eq:O12}
\end{equation}
the four-point function is given by
\begin{equation}
  G(z,\bar z)=\frac{1+|z|+|1-z|}{2\sqrt{|z||1-z|}}.
  \label{eq:G12}
\end{equation}
Thus we find $d_{\mathcal{O}}=2$.

We find that, under the $\epsilon \to 0$ limit, the cross ratios behave as
\ba
&&  z\to
  \begin{cases}\label{limitg}
    0 & (\alpha>0),\\
    1 & (\alpha<0),
  \end{cases}
  \qquad
  \bar z\to
  \begin{cases}
    0 & (\bar\alpha>0),\\
    1 & (\bar\alpha<0),
  \end{cases}\no
&&   \mbox{where}\ \  \alpha=\frac{l-t}{l+L-t}, \ \ \bar\alpha=\frac{l+t}{l+L+t}.
\ea
Thus, if we consider the free scalar CFT example, we find under the time evolution $t>0$:
\begin{equation}
  \Delta S_A^{(2)}=
  \begin{cases}
  \log 2 & (l<t<l+L),\\
    0 & (0<t<l,\ l+L<t).
  \end{cases}
  \label{eq:S2-result}
\end{equation}
This can be understood in the quasiparticle picture by noting that the operator creates a Bell pair as is clear from its form (\ref{eq:O12}). Under the time evolution, each of the pair travels in the left and right directions, respectively. Only when $l<t<l+L$, one of the pair is inside $A$ and thus we find $\log 2$ contribution to the entanglement entropy. 

To extend this to the TEE, we now choose the system to be time-like  $A=\{\,0\le t\le T,\ x=0\,\}$.  We can compute the replicated partition function $\mbox{Tr}[\rho_A^2]$ by performing the following conformal map:
\begin{equation}
  \frac{w}{w+T}=z^{2},\quad \frac{\bar{w}}{\bar{w}-T}=\bar z^{2}.
\end{equation}
 An analysis similar to (\ref{limitg}) shows that
\ba
&&  z\to
  \begin{cases}
    0 & (\alpha>0),\\
    1 & (\alpha<0),
  \end{cases}
  \qquad
  \bar z\to
  \begin{cases}
    0 & (\bar\alpha>0),\\
    1 & (\bar\alpha<0),
  \end{cases}\no
&& \mbox{where}\ \ 
  \alpha=\frac{l-t}{l-T-t},\qquad
  \bar\alpha =\frac{l+t}{l+T+t}.
\ea

\begin{figure}[htbp]
    \includegraphics[width=8cm]{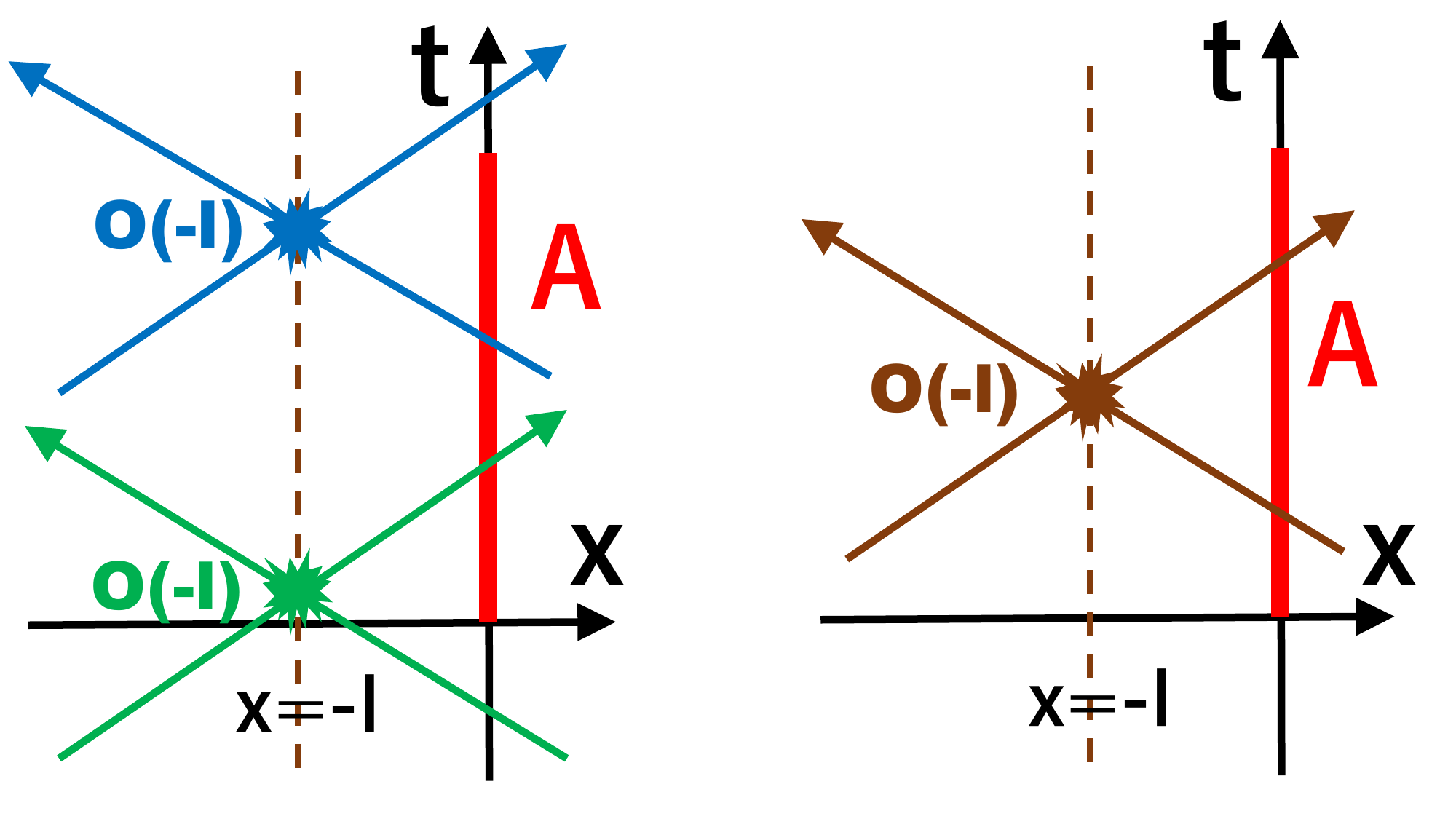}
    \caption{The quasiparticle picture of TEE under the local quench in free scalar CFT. In the left panel, the blue and green light rays show the propagation of the Bell pair which leads to $\Delta S_A^{(2)}=\log 2$ for $-T-l<t<-T+l$ and 
    $-l<t<l$, respectively. The right panel sketches the other time region for which we have  $\Delta S_A^{(2)}=0$.}\label{quanp}
\end{figure}

Therefore, in the massless free scalar CFT example, we find
\begin{equation}
  \Delta S_A^{(2)}=
  \begin{cases}
  \log 2 & (-l<t<l,\ -T-l<t<-T+l),\\
    0 & (\text{others}),
  \end{cases}
  \label{eq:S2-results}
\end{equation}
where we assumed $T>2l$. This is sketched in Fig.~\ref{quanp}.
Notice that as in the same arguments in \cite{He:2014mwa}, these results (\ref{eq:S2-result}) and (\ref{eq:S2-results}) are correct for $S^{(n)}_A$ at any values of the replica number $n$. 

Now we would like to compare this field-theoretic result
with the general results of time-like entanglement entropy in the setup of Fig.\ref{fig:qubitTEEU} with $U$ chosen to be the SWAP gate. In our local quench,  described by (\ref{eq:rho-t}), a Bell pair is created by the operator (\ref{eq:O12}) at time $t=0$ \cite{He:2014mwa} whose trajectory looks like two light rays, traveling in opposite directions. Therefore we can regard $|\psi\lb$ in Fig.\ref{fig:qubitTEEU}
as a Bell pair in a two-qubit system. 
If $A$ intersects with both of the trajectories (right panel of Fig.\ref{quanp}), then we have the trivial result $\Delta S_A^{(n)}=0$ from (\ref{eq:S2-results}). In terms of the equivalent two-qubit system, we can regard this as corresponding to the case $\rho_A$ describes $\rho_{12}$. Indeed (\ref{SWAPS}) shows $S(\rho_{12})=0$ agreeing with the field theory result. If $A$ intersects with only either of the trajectories (left panel of Fig.\ref{quanp}), then we have 
$\Delta S_A^{(n)}=\log 2$. This agrees with $S_1=S_2=\log 2$ as follows from (\ref{SWAPS}).

{\bf 4. Discussion--} 
In this article, we studied the fundamental properties of time-like entanglement entropy (TEE) between two time-like separated regions in $A$ in a bipartite system $AB$. In particular, we proved that its imaginary part has an upper bound given by an amount of quantum entanglement measured by the geometric mean of negativities between $A$ and $B$. The imaginary part of time-like entanglement entropy becomes non-zero only when there is quantum entanglement between the system whose causal influence we are interested in and its environment. Moreover, the imaginary part is enhanced when the causal influence is large. When the total system is maximally entangled, the imaginary part is maximized when the time-evolution of ${\cal H}_1$ completely goes to ${\cal H}_2$. The behavior when $U=\mathrm{SWAP}$ was confirmed also in the two-dimensional free scalar field CFT. In this way, the time-like entanglement is a mixture of quantum entanglement and causal influences. It would be an intriguing future problem to interpret the upper bound from the viewpoints of both holography and resource theory.

{\bf Acknowledgments:}
We are grateful to Kanato Goto, Wu-zhong Guo, Takato Mori and Yuko Urakawa for useful comments.   TT is supported by Inamori Research Institute for Science, Fund for the Promotion of Joint International Research (International Leading Research) No.~26K25627 and JSPS Grant-in-Aid for Scientific Research (B) No.~25K01000.
KT is supported by Grant-in-Aid for JSPS Fellows No.~25KJ1455.
We acknowledge the use of AI tools ChatGPT (Astra 6.3) and Claude (Opus 5.5 and 5.6) to assist with detailed calculations and to plan and structure the proof in the Supplemental Material.


\bibliography{ITEE.bib}


\clearpage
\onecolumngrid
\setcounter{page}{1}
\renewcommand{\thepage}{S\arabic{page}}
\renewcommand{\theequation}{S\arabic{equation}}
\renewcommand{\thefigure}{S\arabic{figure}}
\renewcommand{\thetable}{S\arabic{table}}
\renewcommand*{\theHequation}{supp.\arabic{equation}}
\renewcommand*{\theHsection}{supp.\arabic{section}}
\renewcommand*{\theHsubsection}{\theHsection.\arabic{subsection}}
\renewcommand*{\theHsubsubsection}{\theHsubsection.\arabic{subsubsection}}
\renewcommand*{\theHfigure}{supp.\arabic{figure}}
\renewcommand*{\theHtable}{supp.\arabic{table}}
\pdfbookmark[0]{Supplemental Material}{supplementary-material}

\begin{center}
    {\large\bfseries SUPPLEMENTAL MATERIAL}
\end{center}

\setcounter{section}{0}
\setcounter{subsection}{0}
\setcounter{equation}{0}
\setcounter{figure}{0}
\setcounter{table}{0}
\setcounter{secnumdepth}{2}

\section{Setting and main result}\label{sec:app_setup}

\subsection{Two-time correlations}
\label{sec:app_two_time_correlations}
Let $\ket{\psi}$ be a normalized pure initial state on a finite-dimensional bipartite Hilbert space $\calH_A \otimes \calH_B$.
We consider a unitary time evolution to the final state $\ket{\phi}$,
\begin{equation}
    U:\calH_A \otimes \calH_B \longrightarrow \calH_A \otimes \calH_B, \qquad \ket{\phi} \coloneqq U \ket{\psi}.
    \label{eq:app_evolution}
\end{equation}
We label the initial and final copies of $\calH_A$ by $1$ and $2$, omitting these labels when clear from context.
For arbitrary operators $O_1,O_2$ on $A$, the ordered correlations define the generalized density matrix $\rho_{12}$ on $\calH_A^{(1)} \otimes \calH_A^{(2)}$ through
\begin{equation}
    \Tr[(O_1 \otimes O_2) \rho_{12}] = \mel{\phi}{(O_2 \otimes I_B)U(O_1 \otimes I_B)}{\psi}.
    \label{eq:app_ordered_correlation}
\end{equation}
Setting either operator to the identity gives the marginals
\begin{equation}
    \rho_1 \coloneqq \Tr_B \ketbra{\psi} = \Tr_2 \rho_{12}, \qquad \rho_2 \coloneqq \Tr_B \ketbra{\phi} = \Tr_1 \rho_{12}.
    \label{eq:app_marginals}
\end{equation}
Taking both operators to be the identity gives $\Tr \rho_{12} = 1$.

\subsection{Entropy and negativity}
\label{sec:app_entropy_and_negativity}
Let $\nu_j=\nu_j(X)$ denote the eigenvalues of a complex square matrix $X$, counted with algebraic multiplicity.
For the natural logarithm we take
\begin{equation}
    \Log \nu \coloneqq \log \abs{\nu} + i\arg \nu, \qquad -\pi < \arg \nu \leq \pi, \qquad \nu \neq 0,
    \label{eq:app_branch}
\end{equation}
and set $0 \Log{0} \coloneqq 0$.
We define entropy for any $X$ and the spectral negativity for $\Tr X = 1$ by
\begin{equation}
    S(X) \coloneqq -\sum_j \nu_j \Log \nu_j, \qquad
    N(X) \coloneqq \frac{\sum_j \abs{\nu_j} - 1}{2} = \frac{1}{2}\sum_j(\abs{\nu_j}-\Re\nu_j).
    \label{eq:app_spectral_definitions}
\end{equation}
For $X = \rho_{12}$, these are the timelike entropy and negativity.
Unit trace $\sum_j \nu_j=1$ gives the last equality and hence $N(X) \geq 0$.
The entanglement negativities of $\ket{\psi}$ and $\ket{\phi}$ across bipartition $A:B$ and their geometric mean are
\begin{equation}
    N_i \coloneqq \frac{(\Tr \sqrt{\rho_i})^2 - 1}{2} \quad (i = 1,2), \qquad g \coloneqq \sqrt{N_1N_2} \geq 0.
    \label{eq:app_entanglement_negativities}
\end{equation}

\subsection{Main result}
Let $\Pi_i$ be the orthogonal projector onto $\supp\rho_i$.
Then $\Pi\coloneqq\Pi_1\otimes\Pi_2$ projects onto the product support $\supp\rho_1\otimes\supp\rho_2$.
On this subspace we define the balanced matrix by
\begin{equation}
    \widetilde{\rho_{12}} \coloneqq
    (\rho_1^{-1/4}\otimes\rho_2^{1/4})\,(\Pi\rho_{12}\Pi)\,
    (\rho_1^{1/4}\otimes\rho_2^{-1/4}),
    \label{eq:app_balanced_similarity}
\end{equation}
where inverse powers of $\rho_i$ act on $\supp\rho_i$.

The main result is the following:
\begin{theorem}\label{thm:app_main}
    For arbitrary initial state $\ket{\psi}$ and unitary $U$ in Eq.~\eqref{eq:app_evolution},
    \begin{equation}
        \abs{\Im S(\rho_{12})} \leq \pi g, \qquad 0 \leq N(\rho_{12}) \leq g.
        \label{eq:app_bounds}
    \end{equation}
    If $g = 0$, both quantities vanish.
    For $g > 0$, the equality criteria are
    \begin{align}
        \abs{\Im S(\rho_{12})} = \pi g &\Longleftrightarrow \widetilde{\rho_{12}}^2 = \rho_1 \otimes \rho_2 \Longleftrightarrow \rho_{12}^2 = \rho_1 \otimes \rho_2,
        \label{eq:app_entropy_saturation}\\
        N(\rho_{12}) = g &\Longleftrightarrow \widetilde{\rho_{12}}^\dagger \widetilde{\rho_{12}} = \rho_1 \otimes \rho_2.
        \label{eq:app_negativity_saturation}
    \end{align}
    If $g>0$ and either upper bound is saturated, $\rho_1$ and $\rho_2$ share the same nonzero eigenvalues with multiplicity.
    The entropy bound is saturated if and only if $N(\rho_{12}) = g$ and $\rho_{12}$ has a real spectrum, in which case $\Im S(\rho_{12}) = +\pi g$.
\end{theorem}

\subsection{Different bipartitions and mixed inputs}
\label{sec:app_extensions}
Let $A_i$ be the subsystem observed at time $i$ and $B_i$ its complement, with possibly different dimensions of $A_1$ and $A_2$.
For any unitary
\begin{equation}
    U:\calH_{A_1}\otimes\calH_{B_1}\longrightarrow\calH_{A_2}\otimes\calH_{B_2}
    \label{eq:app_bipartition_unitary}
\end{equation}
the bounds and equality criteria of Theorem~\ref{thm:app_main} hold on the two-time space $\calH_{A_1}\otimes\calH_{A_2}$.

For a mixed input $\rho$ on $A_1B_1$ and operators $O_i$ on $A_i$, the ordered correlation~\eqref{eq:app_ordered_correlation} becomes
\begin{equation}
    \Tr[(O_1 \otimes O_2) \rho_{12}] = \Tr[\rho\,U^\dagger(O_2 \otimes I_{B_2})U(O_1 \otimes I_{B_1})].
    \label{eq:app_mixed_correlation}
\end{equation}
For any purification on $A_1B_1E$ evolving under $U\otimes I_E$, the trace over $E$ recovers Eq.~\eqref{eq:app_mixed_correlation} and hence the same $\rho_{12}$.
Both bounds and their equality criteria therefore hold with the pure-state negativities $N_i$ across $A_i{:}(B_iE)$, given by Eq.~\eqref{eq:app_entanglement_negativities}.

\section{Proof of Theorem~\ref{thm:app_main}}\label{sec:app_main_proof}

We first show that balancing preserves both the nonzero spectrum and the marginals of $\rho_{12}$.
For any positive definite product reference, the imaginary part of the generalized relative entropy is $-\Im S(\rho_{12})$.
We bound its absolute value by a quadratic form.
A trace-norm estimate bounds the spectral negativity by the same quadratic form.
For $g>0$, choosing the reference from the negative parts of the initial and final partial transposes yields both upper bounds and their equality conditions.

\subsection{Balancing on the product support}\label{sec:app_balancing}

The similarity transformation in Eq.~\eqref{eq:app_balanced_similarity} preserves the spectrum of the projected operator $\Pi\rho_{12}\Pi$ on the product support $\supp \rho_1 \otimes \supp \rho_2$.
To show that projecting to this subspace only removes zero eigenvalues, choose orthonormal Schmidt bases independently at the two times and write
\begin{equation}
    \ket{\psi} = \psum_a \psi_a \ket{a}_A\ket{a}_B, \qquad \ket{\phi} = \psum_p \phi_p \ket{p}_A\ket{p}_B, \qquad \psi_a, \phi_p > 0,
    \label{eq:app_schmidt}
\end{equation}
where a prime restricts each sum to positive Schmidt amplitudes.
We complete each local basis and extend the amplitude lists by zeros.
For $\psi_a\phi_q>0$, setting $O_1=\ketbra{b}{a}$ and $O_2=\ketbra{q}{p}$ in Eq.~\eqref{eq:app_ordered_correlation} gives
\begin{equation}
    [\rho_{12}]^{ap}_{bq} = \phi_q U_{pq,ba}\psi_a, \qquad U_{pq,ba} \coloneqq \mel{pq}{U}{ba}.
    \label{eq:app_timelike_entries}
\end{equation}
If $\psi_a\phi_q=0$, both the ordered correlation and the entry $[\rho_{12}]^{ap}_{bq}$ vanish.

Since $[\rho_{12}]^{ap}_{bq}$ vanishes unless $\psi_a\phi_q>0$, we have
\begin{equation}
    \rho_{12} = (\Pi_1 \otimes I)\rho_{12}(I \otimes \Pi_2).
    \label{eq:app_support}
\end{equation}
Applying Sylvester's determinant identity twice to Eq.~\eqref{eq:app_support} and $\Pi^2 = \Pi$ gives
\begin{equation}
    \det(I - \zeta\rho_{12}) = \det(I - \zeta\Pi\rho_{12}) = \det(I - \zeta\Pi\rho_{12}\Pi), \qquad \zeta \in \mathbb C.
    \label{eq:app_compression_determinant}
\end{equation}
Thus $\Pi\rho_{12}\Pi$, and hence $\widetilde{\rho_{12}}$, has the same nonzero eigenvalues as $\rho_{12}$ with the same algebraic multiplicities.
On the product support, the similarity transformation in Eq.~\eqref{eq:app_balanced_similarity} distributes the Schmidt amplitudes in Eq.~\eqref{eq:app_timelike_entries} symmetrically between the row and column,
\begin{equation}
    [\widetilde{\rho_{12}}]^{ap}_{bq} = \sqrt{\frac{\phi_p\psi_b}{\psi_a\phi_q}}\,[\rho_{12}]^{ap}_{bq} = \sqrt{\psi_a\psi_b\phi_p\phi_q}\,U_{pq,ba}.
    \label{eq:app_balanced_entries}
\end{equation}
In particular, the absolute value squared separates into Schmidt weights and transition probabilities,
\begin{equation}
    \abs{[\widetilde{\rho_{12}}]^{ap}_{bq}}^2
    = (\psi_a\psi_b)(\phi_p\phi_q)\abs{U_{pq,ba}}^2.
    \label{eq:app_balanced_moduli}
\end{equation}

By Eq.~\eqref{eq:app_support}, $\Pi\rho_{12}\Pi=(I\otimes\Pi_2)\rho_{12}(\Pi_1\otimes I)$.
Using cyclicity of the partial trace on the second factor together with Eq.~\eqref{eq:app_support} gives
\begin{equation}
    \Tr_2(\Pi\rho_{12}\Pi) = \Tr_2[\rho_{12}(I \otimes \Pi_2)]\Pi_1 = (\Tr_2\rho_{12})\Pi_1 = \rho_1\Pi_1 = \rho_1,
    \label{eq:app_compressed_marginal}
\end{equation}
and similarly, $\Tr_1(\Pi\rho_{12}\Pi)=\rho_2$.
In Eq.~\eqref{eq:app_balanced_similarity}, cyclicity of $\Tr_2$ cancels $\rho_2^{1/4}$ against $\rho_2^{-1/4}$, leaving
\begin{equation}
    \Tr_2 \widetilde{\rho_{12}} = \rho_1^{-1/4} \Tr_2(\Pi\rho_{12}\Pi) \rho_1^{1/4} = \rho_1^{-1/4} \rho_1 \rho_1^{1/4} = \rho_1,
\end{equation}
and similarly $\Tr_1 \widetilde{\rho_{12}} = \rho_2$.
Hence $\Tr \widetilde{\rho_{12}} = 1$.

If $g = 0$, at least one marginal has rank one, so preserving both marginals forces $\widetilde{\rho_{12}} = \rho_1 \otimes \rho_2$ on the product support.
The eigenvalues are therefore nonnegative and sum to one, giving $\Im S(\rho_{12}) = N(\rho_{12}) = 0$.

\subsection{A common bound for arbitrary product references}\label{sec:app_joint_bound}

For any positive definite product reference, we can bound both $N(\rho_{12})$ and $\abs{\Im S(\rho_{12})}/\pi$ by the same quadratic form.
For square matrices $X$ and $R$ of the same size with $R$ invertible, define the generalized relative entropy~\cite{Lindblad:1973vpc}
\begin{equation}
    D(X \Vert R) \coloneqq -S(X) - \Tr(X \Log R) - \Tr(X - R).
    \label{eq:app_relative_entropy}
\end{equation}
We use the principal matrix logarithm off $(-\infty,0]$.
If $R$ has negative real eigenvalues, we add an infinitely small positive imaginary multiple of $I$ to $R$, as in Eq.~\eqref{eq:app_branch}.
For $R > 0$ we write $\log R$.

Let $R>0$ and write $X_{\mu\nu}$ in an orthonormal eigenbasis of $R$ with eigenvalues $r_\mu$.
For a symmetric mean $f$ on positive arguments, homogeneous of degree one with $f(r,r)=r$, define
\begin{equation}
    F_R^f(X) \coloneqq \sum_{\mu,\nu} \frac{\abs{X_{\mu\nu}}^2}{f(r_\mu, r_\nu)}.
    \label{eq:app_quadratic_form}
\end{equation}
Each block between eigenspaces of $R$ contributes its squared norm divided by the mean of the corresponding eigenvalues, so the form is independent of the choice of eigenbasis.
Subtracting $R$ changes only the diagonal entries, whose weights are $1/r_\mu$, giving
\begin{equation}
    F_R^f(X - R) = F_R^f(X) + \Tr R - 2 \Re \Tr X.
    \label{eq:app_center}
\end{equation}
The arithmetic--geometric mean $\AGM(r,r')$ is the common limit under iteration of
\begin{equation}
    (r,r') \longmapsto \left(\frac{r + r'}{2}, \sqrt{rr'}\right), \qquad r,r' > 0.
    \label{eq:app_agm_iteration}
\end{equation}
The modulus $\abs{X} \coloneqq \sqrt{X^\dagger X}$ gives the trace norm $\norm{X}_1 \coloneqq \Tr \abs{X}$.

We will prove the following bounds on the imaginary part of the relative entropy and the trace norm.
\begin{lemma}[Spectral bounds]\label{lem:app_spectral}
    For any square matrix $X$ and any positive definite $R > 0$ of the same size,
    \begin{align}
        \frac{4}{\pi} \abs{\Im D(X \Vert R)} &\leq F_R^{\AGM}(X - R),
        \label{eq:app_imaginary_relative_entropy_bound}\\
        2(\norm{X}_1 - \Re \Tr X) &\leq F_R^{\AGM}(X - R).
        \label{eq:app_trace_norm_bound}
    \end{align}
    Equality in Eq.~\eqref{eq:app_imaginary_relative_entropy_bound} holds if and only if $X$ is Hermitian and $\abs{X} = R$.
    Equality in Eq.~\eqref{eq:app_trace_norm_bound} holds if and only if $X$ is normal and $\abs{X} = R$.
\end{lemma}

For a positive definite product reference $R$, the logarithm is a sum of local operators.
Its trace against $\widetilde{\rho_{12}}$ therefore depends only on the marginals,
\begin{equation}
    \Tr(\widetilde{\rho_{12}}\log R) = \Tr[(\rho_1\otimes\rho_2)\log R] \in \bbR,
    \qquad \Im D(\widetilde{\rho_{12}}\Vert R) = -\Im S(\rho_{12}).
    \label{eq:app_product_log}
\end{equation}
By Weyl's majorant theorem, the trace norm bounds the sum of the eigenvalue moduli.
Equation~\eqref{eq:app_trace_norm_bound} and $\Tr \widetilde{\rho_{12}} = 1$ therefore give
\begin{equation}
    4N(\rho_{12}) = 2\left(\sum_j\abs{\nu_j(\widetilde{\rho_{12}})}-1\right) \leq 2(\norm{\widetilde{\rho_{12}}}_1-1) \leq F_R^{\AGM}(\widetilde{\rho_{12}}-R).
    \label{eq:app_negativity_agm_bound}
\end{equation}
Together with Eqs.~\eqref{eq:app_imaginary_relative_entropy_bound} and \eqref{eq:app_product_log}, this gives
\begin{equation}
    \begin{aligned}
        \frac{4}{\pi} \abs{\Im S(\rho_{12})} &\leq F_R^{\AGM}(\widetilde{\rho_{12}} - R),\\
        4N(\rho_{12}) &\leq F_R^{\AGM}(\widetilde{\rho_{12}} - R).
    \end{aligned}
    \label{eq:app_joint_agm_bound}
\end{equation}

\subsection{Construction of the product reference}\label{sec:app_product_reference}

For $g>0$, we construct a product reference that bounds the right-hand side of Eq.~\eqref{eq:app_joint_agm_bound} by $4g$.
Each local factor is obtained by adding a positive correction to the corresponding marginal.
The two pure states supply these corrections through the negative parts of their partial transposes.
With $\top_B$ denoting partial transposition on $B$, define
\begin{equation}
    \Gamma_1 \coloneqq (\ketbra{\psi})^{\top_B}, \qquad
    \Gamma_2 \coloneqq (\ketbra{\phi})^{\top_B}, \qquad
    \Gamma_{i,-} \coloneqq \frac{\abs{\Gamma_i} - \Gamma_i}{2} \quad (i=1,2).
    \label{eq:app_partial_transposes}
\end{equation}
Tracing $\abs{\Gamma_i} = \Gamma_i + 2 \Gamma_{i,-}$ over $B$ gives
\begin{equation}
    \Tr_B\abs{\Gamma_i} = (\Tr\sqrt{\rho_i})\sqrt{\rho_i} = \rho_i+2\Tr_B \Gamma_{i,-}, \qquad \Tr \Gamma_{i,-} = N_i.
    \label{eq:app_negative_marginal}
\end{equation}
We rescale each correction and set
\begin{equation}
    R_i \coloneqq \rho_i + \frac{2g}{N_i}\Tr_B\Gamma_{i,-} = \rho_i + \frac{g}{N_i} \left[ (\Tr \sqrt{\rho_i}) \sqrt{\rho_i} - \rho_i \right] \quad (i=1,2), \qquad R\coloneqq\frac{R_1\otimes R_2}{1+2g}.
    \label{eq:app_local_reference}
\end{equation}
Each factor $R_i$ dominates $\rho_i$ and has trace $\Tr R_i = 1+2g$, so $R$ is positive definite and has $\Tr R = 1+2g$.
For $N_1=N_2=g>0$, Eqs.~\eqref{eq:app_entanglement_negativities} and \eqref{eq:app_negative_marginal} give
\begin{equation}
    R_i = \sqrt{1+2g}\,\sqrt{\rho_i},\qquad
    R = \frac{R_1 \otimes R_2}{1+2g} = \sqrt{\rho_1 \otimes \rho_2}.
    \label{eq:app_saturated_reference}
\end{equation}

The following lemma bounds the quadratic form in Eq.~\eqref{eq:app_joint_agm_bound} for this choice of reference.
\begin{lemma}[Product reference]\label{lem:app_product}
    For $g > 0$, the product reference in Eq.~\eqref{eq:app_local_reference} satisfies
    \begin{equation}
        F_R^{\AGM}(\widetilde{\rho_{12}} - R) \leq 4g,
        \label{eq:app_product_reference_bound}
    \end{equation}
    with strict inequality if $N_1 \neq N_2$.
\end{lemma}
Equation~\eqref{eq:app_joint_agm_bound} and Lemma~\ref{lem:app_product} give both upper bounds for $g>0$.
Together with the $g=0$ case in Section~\ref{sec:app_balancing}, this proves Eq.~\eqref{eq:app_bounds}.

\subsection{Equality conditions}\label{sec:app_equality}

For $g>0$, the modulus $\abs{\widetilde{\rho_{12}}}$ determines whether the negativity bound is saturated.
The entropy bound is saturated precisely when the negativity bound is saturated and $\rho_{12}$ has a real spectrum.

\subsubsection{Saturation of the negativity bound}
\label{sec:app_negativity_saturation}

Weyl's majorant theorem, Eq.~\eqref{eq:app_trace_norm_bound} and Lemma~\ref{lem:app_product} bound the negativity by $g$ through the trace norm.
Extending this chain with $N_1+N_2\geq2g$ and Eq.~\eqref{eq:app_entanglement_negativities} gives
\begin{equation}
    1 + 2N(\rho_{12}) \leq \norm{\widetilde{\rho_{12}}}_1 \leq 1 + \frac{1}{2} F_R^{\AGM}(\widetilde{\rho_{12}}-R) \leq 1 + 2g \leq \sqrt{(1+2N_1)(1+2N_2)} = \Tr\sqrt{\rho_1 \otimes \rho_2}.
    \label{eq:app_negativity_chain}
\end{equation}
If $N(\rho_{12})=g$, the first three inequalities in Eq.~\eqref{eq:app_negativity_chain} are equalities.
Lemma~\ref{lem:app_product} gives $N_1=N_2=g$, and equality in Eq.~\eqref{eq:app_trace_norm_bound} implies that $\widetilde{\rho_{12}}$ is normal with $\abs{\widetilde{\rho_{12}}}=R$.
By Eq.~\eqref{eq:app_saturated_reference}, squaring $\abs{\widetilde{\rho_{12}}}=R$ proves necessity in Eq.~\eqref{eq:app_negativity_saturation}.

Conversely, if $\widetilde{\rho_{12}}^\dagger \widetilde{\rho_{12}}=\rho_1\otimes\rho_2$, then $\norm{\widetilde{\rho_{12}}}_1=\Tr\sqrt{\rho_1\otimes\rho_2}$ equals the rightmost term in Eq.~\eqref{eq:app_negativity_chain}.
All inequalities from $\norm{\widetilde{\rho_{12}}}_1$ onward are equalities, so $\norm{\widetilde{\rho_{12}}}_1=1+2g$ and Eq.~\eqref{eq:app_trace_norm_bound} is saturated.
By Lemma~\ref{lem:app_spectral}, $\widetilde{\rho_{12}}$ is normal, so its singular values are the moduli of its eigenvalues.
Hence $1+2N(\rho_{12})=\norm{\widetilde{\rho_{12}}}_1=1+2g$.

Saturation also fixes the multiplicities of the Schmidt amplitudes.
Under $\widetilde{\rho_{12}}^\dagger \widetilde{\rho_{12}}=\rho_1\otimes\rho_2$ we have $\Tr(\widetilde{\rho_{12}}^\dagger \widetilde{\rho_{12}})=1$.
In the full product bases, unitarity and Eq.~\eqref{eq:app_balanced_moduli} give
\begin{equation}
    \sum_{a,b,p,q}\abs{U_{pq,ba}}^2(\psi_a\psi_b-\phi_p\phi_q)^2
    = 2 - 2\Tr(\widetilde{\rho_{12}}^\dagger \widetilde{\rho_{12}}) = 0.
    \label{eq:app_schmidt_product_match}
\end{equation}
On the product support, taking $b=a$ and $q=p$ gives $U_{pp,aa}=0$ whenever $\psi_a\neq\phi_p$.
By Eq.~\eqref{eq:app_balanced_entries}, only equal amplitudes can therefore contribute to the diagonal of $\widetilde{\rho_{12}}$.
Summing these entries in either order and using $\Tr_2 \widetilde{\rho_{12}}=\rho_1$ and $\Tr_1 \widetilde{\rho_{12}}=\rho_2$ gives, for every $u>0$,
\begin{equation}
    u^2\#\{a:\psi_a=u\}
    = \sum_{\psi_a=\phi_p=u}[\widetilde{\rho_{12}}]^{ap}_{ap}
    = u^2\#\{p:\phi_p=u\}.
    \label{eq:app_schmidt_multiplicities}
\end{equation}
Thus $\rho_1$ and $\rho_2$ share the same nonzero eigenvalues with multiplicity.

\subsubsection{Saturation of the entropy bound}
\label{sec:app_entropy_saturation}

For a real spectrum, the logarithm in Eq.~\eqref{eq:app_branch} and unit trace give
\begin{equation}
    \Im S(\rho_{12}) = \pi \sum_{\nu_j(\rho_{12}) < 0} \abs{\nu_j(\rho_{12})} = \pi N(\rho_{12}).
    \label{eq:app_real_spectrum_identity}
\end{equation}
If $\abs{\Im S(\rho_{12})}=\pi g$, Eq.~\eqref{eq:app_product_log} and Lemma~\ref{lem:app_product} force equality in Eq.~\eqref{eq:app_imaginary_relative_entropy_bound}.
By Lemma~\ref{lem:app_spectral}, $\widetilde{\rho_{12}}$ is Hermitian, so $\rho_{12}$ has a real spectrum.
Equation~\eqref{eq:app_real_spectrum_identity} gives $N(\rho_{12})=g$ and, conversely, shows that negativity saturation with a real spectrum implies $\Im S(\rho_{12})=+\pi g$.

Under entropy saturation, Eq.~\eqref{eq:app_negativity_saturation} thus gives $\widetilde{\rho_{12}}^2=\widetilde{\rho_{12}}^\dagger \widetilde{\rho_{12}}=\rho_1\otimes\rho_2$.
To transfer this identity to the full space, consider a nonzero entry in Eq.~\eqref{eq:app_timelike_entries}.
Then $\psi_a\phi_q > 0$ and $U_{pq,ba} \neq 0$, so the vanishing sum of squares in Eq.~\eqref{eq:app_schmidt_product_match} gives $\psi_a\psi_b = \phi_p\phi_q$.
Thus $\psi_b = 0$ exactly when $\phi_p = 0$.
The row $ap$ belongs to the product support if and only if the column $bq$ does, so $[\Pi, \rho_{12}] = 0$.
Inserting Eq.~\eqref{eq:app_support} in the product and then using commutation gives
\begin{equation}
    \rho_{12}^2 = \rho_{12}\Pi\rho_{12} = (\Pi\rho_{12}\Pi)^2.
    \label{eq:app_full_square}
\end{equation}
The similarity factor in Eq.~\eqref{eq:app_balanced_similarity} commutes with $\rho_1\otimes\rho_2$, so the square of the projected operator equals $\rho_1\otimes\rho_2$.
This proves both square identities in Eq.~\eqref{eq:app_entropy_saturation}.

Conversely, either square identity fixes the squared eigenvalues of $\rho_{12}$ to be those of $\rho_1\otimes\rho_2$ up to zeros.
Hence the spectrum is real and $1+2N(\rho_{12})=\Tr\sqrt{\rho_1\otimes\rho_2}$.
Since the two ends of Eq.~\eqref{eq:app_negativity_chain} coincide, $N(\rho_{12})=g$, and Eq.~\eqref{eq:app_real_spectrum_identity} yields $\Im S(\rho_{12})=+\pi g$.

Finally, for $U=I$ and identical Schmidt bases at both times, Eq.~\eqref{eq:app_balanced_entries} gives $\widetilde{\rho_{12}}\ket{ab}=\psi_a\psi_b\ket{ba}$.
Squaring this relation shows that every pure input attains both upper bounds.

\section{Proof of Lemma~\ref{lem:app_spectral}}\label{sec:app_spectral_proof}

We first prove the relative entropy bound in Eq.~\eqref{eq:app_imaginary_relative_entropy_bound}.
Applying it to the Hermitian dilation of $X$ will give the trace norm bound in Eq.~\eqref{eq:app_trace_norm_bound}.

\subsection{The imaginary part of the relative entropy}
\label{sec:app_entropy_bound_proof}

A common shift of $X$ and $R$ leaves $X-R$ fixed and makes the relative entropy tend to zero at either end of the imaginary axis.
Integrating from the origin in the two directions gives an upper and a lower bound on its imaginary part.

\subsubsection{Differentiation under a common shift}
\label{sec:app_common_shift}

We shift both arguments by $\zeta I$ and differentiate with respect to $\zeta$.
For $\Re \,\zeta > -\min_\mu r_\mu$, define
\begin{equation}
    \calD(\zeta)\coloneqq D(X+\zeta I\Vert R+\zeta I).
    \label{eq:app_shift}
\end{equation}
The shifted reference $R+\zeta I$ has spectrum in the open right half-plane.
When all $\nu_j + \zeta$ avoid the cut $(-\infty,0]$, differentiating Eq.~\eqref{eq:app_relative_entropy} and taking the real part gives
\begin{equation}
    \Re\calD'(\zeta)
    =\log\abs{\frac{\det(X+\zeta I)}{\det(R+\zeta I)}}
    -\Re\Tr[(X-R)(R+\zeta I)^{-1}].
    \label{eq:app_shift_derivative}
\end{equation}
Both terms can be expressed through the same invertible matrix,
\begin{equation}
    \calX(\zeta) \coloneqq (R+\zeta I)^{-1/2}(X+\zeta I)(R+\zeta I)^{-1/2} = I+(R+\zeta I)^{-1/2}(X-R)(R+\zeta I)^{-1/2}.
    \label{eq:app_shifted_matrix}
\end{equation}
Write $\norm{X}_2^2=\Tr(X^\dagger X)$ for the squared Hilbert--Schmidt norm.
Using cyclicity of the trace and applying $\log s\leq s-1$ to each eigenvalue of $\calX^\dagger\calX>0$ gives
\begin{equation}
    \begin{aligned}
        \Re\calD'(\zeta)
        &= \log\abs{\det\calX}-\Re\Tr(\calX-I) = \frac{1}{2}\Tr\log(\calX^\dagger\calX)-\Re\Tr(\calX-I)\\
        &\leq \frac{1}{2}\Tr(\calX^\dagger\calX-I)-\Re\Tr(\calX-I) = \frac{1}{2}\norm{\calX-I}_2^2.
    \end{aligned}
    \label{eq:app_shift_derivative_bound}
\end{equation}
Equality holds if and only if $\calX$ is unitary.

\subsubsection{Integration along the imaginary axis}
\label{sec:app_ray_integration}
We integrate Eq.~\eqref{eq:app_shift_derivative_bound} along each half of the imaginary axis, accounting separately for jumps across the cut.
Write $\zeta=i \varepsilon t$ with $\varepsilon=\pm1$ and $t\geq0$.
Between crossings of the cut, Eqs.~\eqref{eq:app_shifted_matrix} and \eqref{eq:app_shift_derivative_bound} give, in the eigenbasis of $R$,
\begin{equation}
    \dv{t} [\varepsilon \Im \calD(i \varepsilon t)] = \Re \calD'(i \varepsilon t ) \leq \frac{1}{2} \norm{\calX(i \varepsilon t) - I}_2^2 = \frac{1}{2} \sum_{\mu, \nu} \frac{\abs{(X-R)_{\mu\nu}}^2}{\sqrt{(t^2 + r_\mu^2)(t^2 + r_\nu^2)}}.
    \label{eq:app_ray_bound}
\end{equation}
When $\nu_j + \zeta$ crosses the negative real axis, the argument jumps by $2\pi\varepsilon$.
This contributes a jump of $2\pi \Re \nu_j < 0$ to $\varepsilon \Im \calD$, including the initial jump for $\varepsilon = -1$ when $\nu_j$ is negative real.
At a zero of $\nu_j + \zeta$, the contribution to $\calD$ is continuous, and the logarithmic singularity in the derivative is integrable.

Expanding both logarithms to first order at infinity cancels $\Tr(X - R)$, so $\calD(\zeta) = O(\abs{\zeta}^{-1})$ along either ray.
Since each jump is negative, integration of Eq.~\eqref{eq:app_ray_bound} along either ray gives
\begin{equation}
    - \varepsilon \Im D(X \Vert R) \leq \frac{1}{2} \sum_{\mu,\nu} \abs{(X-R)_{\mu\nu}}^2 \int_0^\infty \frac{\dd{t}}{\sqrt{(t^2 + r_\mu^2)(t^2 + r_\nu^2)}} = \frac{\pi}{4} F_R^{\AGM}(X-R).
    \label{eq:app_agm_integral}
\end{equation}
The last equality is Gauss's integral formula for the arithmetic--geometric mean.
Taking both signs of $\varepsilon$ proves Eq.~\eqref{eq:app_imaginary_relative_entropy_bound}.

\subsubsection{Equality conditions}
\label{sec:app_entropy_equality}

Suppose Eq.~\eqref{eq:app_imaginary_relative_entropy_bound} is saturated and choose the ray with $-\varepsilon\Im D(X\Vert R)\geq0$.
Each jump of $\varepsilon\Im\calD$ is downward.
Equality in Eq.~\eqref{eq:app_agm_integral} therefore forces the nonnegative difference between the two sides of Eq.~\eqref{eq:app_shift_derivative_bound} to have zero integral.
For $t>\max_j\abs{\nu_j}$, this difference is continuous and hence vanishes identically.
Thus $\calX(\varepsilon it)$ is unitary for all such $t$, which gives
\begin{equation}
    \begin{aligned}
        0 &= (X + \varepsilon itI)^\dagger(R^2 + t^2I)^{-1/2} (X + \varepsilon itI) - (R^2 + t^2I)^{1/2}\\
        &= \varepsilon i(X^\dagger - X) + \frac{X^\dagger X - R^2}{t} + O(t^{-2}).
    \end{aligned}
    \label{eq:app_large_shift_expansion}
\end{equation}
The constant and $1/t$ terms give $X = X^\dagger$ and $\abs{X} = R$.
Conversely, if $X$ is Hermitian and $\abs{X} = R$, $X$ and $R$ share an eigenbasis.
Each negative eigenvalue contributes $4 \abs{\nu_j}$ to both sides of Eq.~\eqref{eq:app_imaginary_relative_entropy_bound}, and each positive eigenvalue contributes zero.

\subsection{Hermitian dilation}
\label{sec:app_trace_norm_proof}
To express the trace norm as an imaginary part, consider the Hermitian dilation
\begin{equation}
    H_X \coloneqq \mqty(0 & X \\ X^\dagger & 0).
    \label{eq:app_dilation}
\end{equation}
By the singular value decomposition of $X$, the negative eigenvalues of $H_X$ sum to $-\norm{X}_1$.
Since $H_X$ and $H_X\log(R\oplus R)$ have zero diagonal blocks, Eqs.~\eqref{eq:app_branch} and \eqref{eq:app_relative_entropy} give
\begin{equation}
    -\Im D(H_X \Vert R \oplus R) = \Im S(H_X) = \pi \norm{X}_1.
    \label{eq:app_dilation_entropy}
\end{equation}
Applying Eq.~\eqref{eq:app_imaginary_relative_entropy_bound} with reference $R\oplus R$ and using the symmetry of the mean gives
\begin{equation}
    4 \norm{X}_1 \leq F_{R \oplus R}^{\AGM}(H_X - (R \oplus R)) = F_R^{\AGM}(X) + F_R^{\AGM}(X^\dagger) + 2 \Tr R = 2F_R^{\AGM}(X) + 2 \Tr R.
\end{equation}
Dividing by two and subtracting $2\Re\Tr X$ gives Eq.~\eqref{eq:app_trace_norm_bound} by Eq.~\eqref{eq:app_center}.
Since $H_X$ is Hermitian, equality holds if and only if $\abs{H_X} = R \oplus R$.
As $H_X^2=XX^\dagger\oplus X^\dagger X$, this is equivalent to $X$ being normal with $\abs{X}=R$.

\section{Proof of Lemma~\ref{lem:app_product}}\label{sec:app_product_proof}

With $\Tr\widetilde{\rho_{12}}=1$ and $\Tr R=1+2g$, the centering identity in Eq.~\eqref{eq:app_center} gives
\begin{equation}
    F_R^{\AGM}(\widetilde{\rho_{12}}-R)
    = F_R^{\AGM}(\widetilde{\rho_{12}})+2g-1.
    \label{eq:app_product_centering}
\end{equation}
It therefore suffices to bound the uncentered form by $\Tr R=1+2g$.
In the Schmidt bases, $R$ is diagonal and Eq.~\eqref{eq:app_balanced_moduli} expresses the uncentered form as a sum over transitions.

\subsection{Transition probabilities on the Schmidt supports}\label{sec:app_substochastic_reduction}

The second geometric iterate in Eq.~\eqref{eq:app_agm_iteration} gives an algebraic lower bound on the denominator in Eq.~\eqref{eq:app_quadratic_form},
\begin{equation}
    M(r,r')\coloneqq\sqrt{\frac{r+r'}{2}\sqrt{rr'}},\qquad
    \sqrt{rr'}\leq M(r,r')\leq\AGM(r,r').
    \label{eq:app_second_geometric_iterate}
\end{equation}
The inequalities follow from monotonicity of the geometric iterates.
Write $r_{ap}\coloneqq\mel{ap}{R}{ap}$.
For a transition $ba\to pq$ on the Schmidt supports, the probability and its coefficient are
\begin{equation}
    W_{pq,ba}\coloneqq\abs{U_{pq,ba}}^2,\qquad
    F_{pq,ba}\coloneqq\frac{\psi_a\psi_b\phi_p\phi_q}{(1+2g)M(r_{ap},r_{bq})}.
    \label{eq:app_kernel}
\end{equation}
By Eq.~\eqref{eq:app_balanced_moduli}, replacing the AGM by $M$ and dividing by $\Tr R$ gives
\begin{equation}
    \frac{F_R^{\AGM}(\widetilde{\rho_{12}})}{1+2g}
    \leq\frac{F_R^M(\widetilde{\rho_{12}})}{1+2g}
    =\psum_{a,b,p,q}W_{pq,ba}F_{pq,ba}.
    \label{eq:app_transition_sum}
\end{equation}
By unitarity, the full matrix of transition probabilities is doubly stochastic.
Its restriction $W$ to the initial and final Schmidt supports is doubly substochastic, meaning that its entries are nonnegative and
\begin{equation}
    \psum_{a,b}W_{pq,ba}\leq1,\qquad
    \psum_{p,q}W_{pq,ba}\leq1.
    \label{eq:app_row_column_constraints}
\end{equation}
The matrix is rectangular when the two Schmidt ranks differ.

These constraints suffice for the following bound.
\begin{proposition}[Doubly substochastic matrices]\label{prop:app_substochastic_bound}
    Consider two finite lists of positive Schmidt amplitudes of unit Euclidean norm, with $g>0$.
    For the reference in Eq.~\eqref{eq:app_local_reference} and every doubly substochastic matrix $W=(W_{pq,ba})$,
    \begin{equation}
        \calF(W) \coloneqq \psum_{a,b,p,q} W_{pq,ba} F_{pq,ba} \leq 1.
        \label{eq:app_substochastic_bound}
    \end{equation}
    The inequality is strict if $N_1 \neq N_2$.
\end{proposition}

To sum the bounds on individual rows and columns, we normalize each list of Schmidt amplitudes by its sum,
\begin{equation}
    \hat{\psi}_a\coloneqq\frac{\psi_a}{\Tr\sqrt{\rho_1}}=\frac{\psi_a}{\psum_b\psi_b},\qquad
    \hat{\phi}_p\coloneqq\frac{\phi_p}{\Tr\sqrt{\rho_2}}=\frac{\phi_p}{\psum_q\phi_q}.
    \label{eq:app_normalized_amplitudes}
\end{equation}
For $N_1=N_2$, Eq.~\eqref{eq:app_saturated_reference} gives $r_{ap}=\psi_a\phi_p$.
Using $M(r,r')\geq\sqrt{rr'}$ and completing the square gives
\begin{equation}
    2F_{pq,ba}\leq 2\sqrt{\hat{\psi}_a\hat{\psi}_b\hat{\phi}_p\hat{\phi}_q}
    \leq\hat{\phi}_p\hat{\phi}_q+\hat{\psi}_a\hat{\psi}_b.
    \label{eq:app_equal_negativities}
\end{equation}
After multiplication by $W_{pq,ba}$, the row and column sums bound the two contributions by one each.
This proves Eq.~\eqref{eq:app_substochastic_bound} for equal negativities.

\subsection{The row contribution and the column remainder}\label{sec:app_column_balance}

For unequal negativities, the local factors of $R$ modify the square in Eq.~\eqref{eq:app_equal_negativities}.
Exchanging the spectra and transposing $W$ preserves $\calF(W)$ by symmetry of $M$.
Take $0<N_1<N_2$ and write $\alpha\coloneqq g/N_2=\sqrt{N_1/N_2}$.
Since $g/N_1=1/\alpha$, Eq.~\eqref{eq:app_local_reference} gives
\begin{equation}
    \frac{\alpha\mel{a}{R_1}{a}}{1+2N_1}
    =\hat\psi_a\big[1-(1-\alpha)\hat\psi_a\big],\qquad
    \frac{\mel{p}{R_2}{p}}{1+2N_2}
    =\hat\phi_p\big[\alpha+(1-\alpha)\hat\phi_p\big].
    \label{eq:app_local_factors}
\end{equation}
The factor multiplying the input amplitude and its mean are
\begin{equation}
    w_a\coloneqq 1-(1-\alpha)\hat\psi_a,\qquad
    \bar w\coloneqq\psum_a\hat\psi_a w_a=\frac{\alpha(1+2g)}{1+2N_1}.
    \label{eq:app_mean_weight}
\end{equation}
The last equality follows by taking the trace.
Since $0<\alpha<1$ and $0<\hat\psi_a<1$, we have $0<w_a<1$.
Thus the normalized input reference has diagonal entries $\hat\psi_a w_a/\bar w$.

The row term must be the same for every input column.
We therefore use the mean $\bar w$ in the square completion underlying Eq.~\eqref{eq:app_equal_negativities}.
For any $x\in\bbR$,
\begin{equation}
    2\bar w x=\bar w^2x^2+1-(1-\bar w x)^2.
    \label{eq:app_weighted_square}
\end{equation}
For a fixed transition, take $x^2=\hat\phi_p\hat\phi_q/(\hat\psi_a\hat\psi_b)$ with $x>0$.
Multiplying $\bar w^2 x^2$ by the column weight $\hat\psi_a\hat\psi_b$ gives the row term $\bar w^2\hat\phi_p\hat\phi_q$.
We separate this term from the exact coefficient and define $K_{pq,ba}$ as the signed remainder per unit column weight,
\begin{equation}
    2\bar w F_{pq,ba}
    =\bar w^2\hat\phi_p\hat\phi_q+\hat\psi_a\hat\psi_b K_{pq,ba}.
    \label{eq:app_transition_term}
\end{equation}
At $x=1$, Eq.~\eqref{eq:app_weighted_square} gives the normalization of the column terms.
With $\lambda_a\coloneqq1-w_a=(1-\alpha)\hat\psi_a\in(0,1)$, we have $\psum_a\hat\psi_a\lambda_a=1-\bar w$ and hence
\begin{equation}
    2\bar w-\bar w^2
    =1-(1-\bar w)^2
    =\psum_{a,b}\hat\psi_a\hat\psi_b(1-\lambda_a\lambda_b).
    \label{eq:app_mass_split}
\end{equation}
Summing Eq.~\eqref{eq:app_transition_term} against $W$ and applying the row constraint yields
\begin{equation}
    \begin{aligned}
        2\bar w\calF(W)
        &=\bar w^2\psum_{p,q}\hat\phi_p\hat\phi_q\psum_{a,b}W_{pq,ba}
         +\psum_{a,b}\hat\psi_a\hat\psi_b\psum_{p,q}W_{pq,ba}K_{pq,ba}\\
        &\leq\bar w^2+\psum_{a,b}\hat\psi_a\hat\psi_b\psum_{p,q}W_{pq,ba}K_{pq,ba}.
    \end{aligned}
    \label{eq:app_row_column_decomposition}
\end{equation}
Subtracting $2\bar w$ from both sides of Eq.~\eqref{eq:app_row_column_decomposition} and using Eq.~\eqref{eq:app_mass_split} gives
\begin{equation}
    2\bar w[\calF(W)-1]\leq\psum_{a,b}\hat\psi_a\hat\psi_b
    \left[\psum_{p,q}W_{pq,ba}K_{pq,ba}-(1-\lambda_a\lambda_b)\right].
    \label{eq:app_column_excess}
\end{equation}

\subsection{Sharing the diagonal deficit}
\label{sec:app_diagonal_deficit}

A deficit in column $aa$ can compensate for an excess in the columns $ab$ and $ba$ with $b\neq a$.
In Eq.~\eqref{eq:app_column_excess}, the ratio of the diagonal weight to the total weight of those off-diagonal columns is
\begin{equation}
    \frac{\hat{\psi}_a^2}{\psum_{b\neq a}(\hat{\psi}_a\hat{\psi}_b+\hat{\psi}_b\hat{\psi}_a)}
    = \frac{\hat{\psi}_a}{2(1-\hat{\psi}_a)}.
    \label{eq:app_weight_ratio}
\end{equation}
The column constraint bounds the sum in column $aa$ by $\max\{0,\max_{p,q}K_{pq,aa}\}$.
Multiplying the resulting deficit by the ratio in Eq.~\eqref{eq:app_weight_ratio} gives the increment per unit weight available for the other columns,
\begin{equation}
    \delta_a\coloneqq\frac{\hat{\psi}_a}{2(1-\hat{\psi}_a)}
    \left[1-\lambda_a^2-\max\left\{0,\max_{p,q}K_{pq,aa}\right\}\right].
    \label{eq:app_diagonal_increment}
\end{equation}

The next proposition bounds the excess of $K_{pq,ba}$ over $1-\lambda_a\lambda_b$ by a single increment.
\begin{proposition}[Transition bound]\label{prop:app_transition_bound}
    Suppose $0<N_1<N_2$.
    Then $\delta_a>0$ for every input label.
    For $a\neq b$ with $\hat{\psi}_a\geq\hat{\psi}_b$, every output pair on the Schmidt support satisfies
    \begin{equation}
        K_{pq,ba}<1-\lambda_a\lambda_b+\delta_a.
        \label{eq:app_transition_bound}
    \end{equation}
\end{proposition}

For every $W$ in Proposition~\ref{prop:app_substochastic_bound}, Eq.~\eqref{eq:app_diagonal_increment} gives
\begin{equation}
    \psum_{p,q}W_{pq,aa}K_{pq,aa}-(1-\lambda_a^2)
    \leq -\frac{2(1-\hat{\psi}_a)}{\hat{\psi}_a}\delta_a.
    \label{eq:app_diagonal_column}
\end{equation}
For $a\neq b$, symmetry under $(a,q)\leftrightarrow(b,p)$ and Eq.~\eqref{eq:app_transition_bound} give the strict upper bound $1-\lambda_a\lambda_b+\delta_a+\delta_b$ on $K_{pq,ba}$.
Since $\lambda_a,\lambda_b<1$ and both increments are positive, this upper bound is positive.
The column constraint in Eq.~\eqref{eq:app_row_column_constraints} thus preserves strictness even when the entire column vanishes,
\begin{equation}
    \psum_{p,q} W_{pq,ba}K_{pq,ba}-(1-\lambda_a\lambda_b)<\delta_a+\delta_b,\qquad a\neq b.
    \label{eq:app_distinct_column}
\end{equation}
Since $N_1>0$, at least one pair of distinct input labels occurs.
Summing Eqs.~\eqref{eq:app_diagonal_column} and \eqref{eq:app_distinct_column} with the weights in Eq.~\eqref{eq:app_column_excess} cancels the increments,
\begin{equation}
    2\bar{w}[\calF(W)-1]
    <\psum_{a\neq b}\hat{\psi}_a\hat{\psi}_b(\delta_a+\delta_b)
    -2\psum_a\hat{\psi}_a(1-\hat{\psi}_a)\delta_a=0.
    \label{eq:app_strict_column_bound}
\end{equation}
This proves Proposition~\ref{prop:app_substochastic_bound}.
For the physical transition matrix, Eq.~\eqref{eq:app_transition_sum} now gives $F_R^{\AGM}(\widetilde{\rho_{12}})\leq 1+2g$, strictly if $N_1\neq N_2$.
Equation~\eqref{eq:app_product_centering} then proves Lemma~\ref{lem:app_product}.

\section{Proof of Proposition~\ref{prop:app_transition_bound}}\label{sec:app_local_comparison}

The product structure of $R$ pairs the output $q$ with the input $a$ and the output $p$ with the input $b$.
Indeed, the eigenvalues satisfy $r_{ap}r_{bq}=r_{aq}r_{bp}$.
Dividing out the Schmidt amplitudes in Eq.~\eqref{eq:app_local_factors} leaves the dimensionless factor
\begin{equation}
    \omega_{aj}\coloneqq
    \frac{(1+2g)r_{aj}}{(1+2N_1)(1+2N_2)\hat\psi_a\hat\phi_j}
    =w_a\left(1+\frac{1-\alpha}{\alpha}\hat\phi_j\right).
    \label{eq:reference_factor}
\end{equation}
For a fixed transition $ba\to pq$, write $K=K_{pq,ba}$.
The row term divided by the column weight in Eq.~\eqref{eq:app_transition_term} is the square of
\begin{equation*}
    z\coloneqq\bar w\sqrt{\frac{\hat\phi_p\hat\phi_q}{\hat\psi_a\hat\psi_b}}.
\end{equation*}
Using $M(r,r')\geq\sqrt{rr'}$ in Eqs.~\eqref{eq:app_kernel} and \eqref{eq:app_transition_term} gives
\begin{equation}
    K\leq\frac{2z}{\sqrt{\omega_{aq}\omega_{bp}}}-z^2
    =\frac{1}{\omega_{aq}\omega_{bp}}
       -\left(z-\frac{1}{\sqrt{\omega_{aq}\omega_{bp}}}\right)^2.
    \label{eq:kernel_first_square}
\end{equation}
Multiplication by $\omega_{bp}$ makes the first term depend only on $a,q$.
We compare $\omega_{bp}K-1$ with the increment $\delta_a$ from column $aa$.
The affine dependence of $w_b$ on $\hat\psi_b$ will then allow us to remove $\omega_{bp}$.

\subsection{The diagonal column}\label{sec:variance_diagonal}

Fix $a$.
The output amplitude at which Eq.~\eqref{eq:reference_factor} equals one is the ratio of the local Born probability to the reference eigenvalue.
Measuring each output in units of this dual amplitude gives
\begin{equation}
    \hat\psi_a^\vee\coloneqq\frac{\psi_a^2}{\mel{a}{R_1}{a}}=\frac{\alpha\hat\psi_a}{w_a},
    \qquad y_j\coloneqq\frac{\hat\phi_j}{\hat\psi_a^\vee},
    \qquad\omega_{aj}=w_a+\lambda_a y_j.
    \label{eq:dual_amplitude_scale}
\end{equation}
The complement $d_a\coloneqq1-\hat\psi_a^\vee$ satisfies $w_a d_a=1-\hat\psi_a$, so $0<\hat\psi_a^\vee,d_a<1$.

In column $aa$ the ratio $z$ is proportional to the geometric mean $t=\sqrt{y_p y_q}$.
The coefficient is fixed by the trace of the reference,
\begin{equation}
    z=w_a s_a t,\qquad
    s_a\coloneqq\frac{\alpha\bar w}{w_a^2}
    =\frac{(\hat\psi_a^\vee)^2\Tr R_2}{\psi_a^2}.
    \label{eq:diagonal_scale}
\end{equation}
Substitution of $\psi_a^2=(1+2N_1)\hat\psi_a^2$ and $\hat\psi_a=\lambda_a+w_a\hat\psi_a^\vee$ yields
\begin{equation}
    \frac{\hat\psi_a(1-s_a)}{\lambda_a}
    =d_a^2+\frac{(\hat\psi_a^\vee)^2(1-\psi_a^2)}{\alpha\psi_a^2},
    \qquad 0<s_a\leq 1-\lambda_a d_a^2<1.
    \label{eq:input_loss_identity}
\end{equation}

Since $\sqrt{\omega_{ap}\omega_{aq}}\geq w_a+\lambda_a t$, Eq.~\eqref{eq:kernel_first_square} gives
\begin{equation*}
    1-\lambda_a^2-K_{pq,aa}
    \geq1-\lambda_a^2-\frac{2w_a s_a t}{w_a+\lambda_a t}+w_a^2s_a^2t^2.
\end{equation*}
Multiplying by the ratio of column weights in Eq.~\eqref{eq:app_diagonal_increment} and completing the square gives a lower bound in units of $\lambda_a^2$,
\begin{equation}
    \frac{\delta_a}{\lambda_a^2}\geq\min_t G_a(t),\qquad
    G_a(t)\coloneqq\frac{\hat\psi_a(1-s_a)}{\lambda_a d_a}
    +\frac{\hat\psi_a w_a}{2d_a\lambda_a^2}
        \left[(1-s_a t)^2+\frac{2\lambda_a s_a(1-t)^2}{w_a+\lambda_a t}\right]\geq d_a.
    \label{eq:variance_diagonal_squares}
\end{equation}
The minimum runs over $t=0$ and all $t=\sqrt{y_p y_q}$ on the output Schmidt support, as in Eq.~\eqref{eq:app_diagonal_increment}.
The last inequality follows from Eq.~\eqref{eq:input_loss_identity} and proves $\delta_a>0$.
On $[0,1]$ both squared numerators decrease while $w_a+\lambda_a t$ increases, so $G_a$ decreases.

\subsection{Eliminating one output label}\label{sec:kernel_off_diagonal}

In this subsection and the next, fix $q$ and write $y=y_q$ and $\omega=\omega_{aq}$.
Measure the excess of $\omega_{bp}K$ in the same units as the diagonal bound.
Equation~\eqref{eq:kernel_first_square} gives
\begin{equation}
    E\coloneqq\frac{\omega_{bp}K-1}{\lambda_a^2}
    \leq\frac{1-y}{\lambda_a\omega}.
    \label{eq:kernel_required_excess}
\end{equation}
If $E\leq d_a$, Eq.~\eqref{eq:variance_diagonal_squares} already gives $E\leq\delta_a/\lambda_a^2$.
Suppose $E>d_a$, so $0<y\leq\omega<1$ and $1-y>\lambda_a d_a\omega$.

In the weighted expression, $p$ enters only through $\gamma\coloneqq\sqrt{r_{ap}/r_{bq}}$.
With $\tau\coloneqq s_a w_b$, the product form of $R$ in Eq.~\eqref{eq:reference_factor} gives $z\sqrt{\omega_{bp}/\omega}=\tau y\gamma$.
Substituting $M$ from Eq.~\eqref{eq:app_second_geometric_iterate} into Eq.~\eqref{eq:app_kernel} gives
\begin{equation}
    \omega_{bp}K=2\tau y m-\omega\tau^2 y^2\gamma^2,\qquad
    m\coloneqq\frac{r_{ap}}{M(r_{ap},r_{bq})},\qquad
    m^2=\frac{2\gamma^3}{1+\gamma^2}=2\gamma-1+\frac{(\gamma-1)^2}{1+\gamma^2}.
    \label{eq:kernel_joint}
\end{equation}

To cancel the quadratic term, split the linear term using the total output amplitude outside $q$, weighted by $\lambda_a$,
\begin{equation*}
    h\coloneqq\lambda_a\psum_{j\ne q}\hat\phi_j=\lambda_a(1-\hat\phi_q),
    \qquad 1-h=\omega-\lambda_a d_a y.
\end{equation*}
Completing squares in $1-h-\omega\tau ym$ and $1-ym$ yields
\begin{equation*}
    2\tau ym\leq\frac{(1-h)^2}{\omega}+h\tau+\tau y^2(\omega\tau+h)m^2.
\end{equation*}
Since $\omega+h\geq1$ and $\tau\leq1$, we have $\omega\tau+h\geq\tau$.
Applying Cauchy--Schwarz to $(\omega\tau+h)(\gamma-1)=[\omega\tau(\gamma-1)-h]+h\gamma$ gives
\begin{equation*}
    (\omega\tau+h)\frac{(\gamma-1)^2}{1+\gamma^2}
    \leq\frac{[\omega\tau(\gamma-1)-h]^2+h^2}{\omega\tau+h}
    \leq\frac{[\omega\tau(\gamma-1)-h]^2}{\omega\tau}+\frac{h^2}{\tau}.
\end{equation*}
Adding $(\omega\tau+h)(2\gamma-1)$ now gives
\begin{equation*}
    (\omega\tau+h)m^2\leq\omega\tau\gamma^2+h+\frac{h^2}{\tau}\left(1+\frac1\omega\right).
\end{equation*}
The $\gamma^2$ terms in Eq.~\eqref{eq:kernel_joint} cancel, leaving
\begin{equation}
    \omega_{bp}K\leq\frac{(1-h)^2}{\omega}+h\tau(1+y^2)+h^2y^2(1+1/\omega).
    \label{eq:kernel_variance_square}
\end{equation}

\subsection{Comparing the two columns}\label{sec:kernel_diagonal_comparison}

\subsubsection{The variance of the output amplitude}

Writing $hy$ in Eq.~\eqref{eq:kernel_variance_square} in terms of the Bernoulli variance $V(t)\coloneqq t(1-t)$ gives
\begin{equation}
    Y_q\coloneqq\frac{V(\hat\phi_q)}{\hat\psi_a^\vee}=\frac{hy}{\lambda_a},
    \qquad Y_q-d_a=\frac{V(\hat\phi_q)-V(\hat\psi_a^\vee)}{\hat\psi_a^\vee}
    =(\hat\phi_q-d_a)(1-y).
    \label{eq:normalized_output_variance}
\end{equation}
In Eq.~\eqref{eq:kernel_variance_square}, write $h\tau=h-h(1-\tau)$.
Using $1-h=\omega-\lambda_a d_a y$ isolates the variance difference,
\begin{equation*}
    \frac{(1-h)^2}{\omega}+h(1+y^2)-1
    =\lambda_a y(Y_q-d_a)+\frac{\lambda_a^2d_a^2y^2}{\omega}.
\end{equation*}
Since $\tau=s_aw_b\leq s_a$, Eq.~\eqref{eq:input_loss_identity} gives $1-\tau\geq\lambda_a d_a^2$.
We apply this bound to $-h(1-\tau)(1+y^2)$ and use $1/\omega\leq1/y$ in the remaining terms.
Subtracting one from both sides of Eq.~\eqref{eq:kernel_variance_square} and dividing by $\lambda_a^2$ then gives
\begin{align}
    E&\leq\frac{y}{\lambda_a}(Y_q-d_a)+Y_q(Y_q+1-\hat\phi_q)
       +d_a^2[y-(1-\hat\phi_q)(1+y^2)],\notag\\
    E-d_a&\leq\left[\left(1+Y_q+\frac{w_a y}{\lambda_a}\right)(1-y)
       -d_a y\hat\phi_q\right](\hat\phi_q-d_a).
    \label{eq:kernel_variance_bound}
\end{align}
The second line follows by dropping $-d_a^2(1-y)(1-\hat\phi_q)$ and factoring.
By Eq.~\eqref{eq:kernel_required_excess}, the bracket is at least $y[(1-y)/\lambda_a-d_a\hat\phi_q]>0$.
Thus $E>d_a$ implies $d_a<\hat\phi_q<\hat\psi_a^\vee$, so $\hat\psi_a^\vee>1/2$.
All $y_j<1$ since the other amplitudes sum to $1-\hat\phi_q<\hat\psi_a^\vee$.

Since $\hat\phi_q=(1-d_a)y\geq y-d_a>0$, we have
\begin{equation*}
    Y_q+d_a(\hat\phi_q-d_a)
    = y-\hat\phi_q(y-d_a)-d_a^2
    \leq y-(y-d_a)^2-d_a^2\leq\frac{1}{2}.
\end{equation*}
Substitute $Y_q\leq 1/2-d_a(\hat\phi_q-d_a)$ in Eq.~\eqref{eq:kernel_variance_bound}.
Bounding $\hat\phi_q$ below by $\hat\phi_q-d_a$ in the negative term combines the two coefficients $1-y$ and $y$.
Equation~\eqref{eq:normalized_output_variance} then gives
\begin{equation}
    E-d_a\leq
    \left(\frac{3}{2}+\frac{w_a y}{\lambda_a}\right)(Y_q-d_a)-d_a(\hat\phi_q-d_a)^2.
    \label{eq:variance_upper}
\end{equation}

\subsubsection{The matching contribution from the diagonal}

Since $G_a$ decreases on $[0,1]$, it suffices to show $E\leq G_a(t)$ at each $t=y_j\geq y$.
Each geometric mean is bounded by its larger factor, and the label $q$ covers every argument below $y$.
For these $t$ the two differences in
\begin{equation*}
    Y_q-d_a\leq(\hat\phi_j-d_a)(1-t)\leq(\hat\psi_a^\vee)^2V(t)
\end{equation*}
are $(t-y)(1-\hat\phi_j-\hat\phi_q)$ and $d_a(1-t)(1-\hat\phi_j)$.
The first vanishes for $j=q$ and is nonnegative for distinct labels by normalization.
The coefficient $w_a y/\lambda_a$ in Eq.~\eqref{eq:variance_upper} multiplies this variance, so we write
\begin{equation*}
    T_a(t)\coloneqq\frac{w_a}{\lambda_a}V(t).
\end{equation*}
Substituting the variance bound into Eq.~\eqref{eq:variance_upper} gives
\begin{equation}
    E-d_a\leq(\hat\psi_a^\vee)^2
    \left[\frac{3}{2}V(t)+yT_a(t)\right]
    -d_a(\hat\phi_q-d_a)^2.
    \label{eq:output_variance_share}
\end{equation}

The same variance appears in the diagonal square in Eq.~\eqref{eq:variance_diagonal_squares}.
The cross term in $(1-s_a t)^2=[(1-t)+(1-s_a)t]^2$ is $2(1-s_a)V(t)$.
Using $\hat\psi_a=\lambda_a+w_a\hat\psi_a^\vee$ and $1-t\geq V(t)$, we obtain
\begin{equation}
    2d_aG_a(t)\geq
    \frac{2\hat\psi_a(1-s_a)}{\lambda_a}[1+T_a(t)]
    +\frac{w_a(1-t)^2}{\lambda_a}\left(1+\frac{2\hat\psi_a s_a}{\omega_{aj}}\right)
    +\hat\psi_a^\vee T_a(t)^2.
    \label{eq:diagonal_cross_term}
\end{equation}

The partial trace $\Tr_2 R=R_1$ gives $\psum_j\hat\psi_a^\vee r_{aj}=\psi_a^2\leq1$.
The output normalization and $N_1=\alpha^2N_2$ give $w_a^2\phi_j^2/t^2=\hat\psi_a^2(\alpha^2+2N_1)$.
Combining these identities with Eqs.~\eqref{eq:reference_factor} and \eqref{eq:diagonal_scale} gives
\begin{equation}
    (\hat\psi_a^\vee)^2\phi_j^2
    =(\hat\psi_a^\vee r_{aj})\frac{\hat\psi_a s_a t}{\omega_{aj}}
    \leq\frac{\hat\psi_a s_a t}{\omega_{aj}},\qquad
    1-\psi_a^2+w_a^2\left(\frac{\phi_j^2}{t^2}-1\right)=2\lambda_a w_a d_a.
    \label{eq:reference_trace_share}
\end{equation}
For the input term, Eq.~\eqref{eq:input_loss_identity} and $\alpha\psi_a^2\leq w_a$ give
\begin{equation*}
    \frac{\hat\psi_a(1-s_a)}{\lambda_a}\geq d_a^2+\frac{(\hat\psi_a^\vee)^2(1-\psi_a^2)}{w_a}.
\end{equation*}
For the output term, $\phi_j^2\leq1$ and $2+t\geq3(1+t)/2$ give
\begin{equation*}
    1+\frac{2\hat\psi_a s_a}{\omega_{aj}}
    \geq(\hat\psi_a^\vee)^2\phi_j^2\frac{2+t}{t}
    \geq\frac{3(\hat\psi_a^\vee)^2(\phi_j^2-t^2)}{2V(t)}.
\end{equation*}

In Eq.~\eqref{eq:diagonal_cross_term}, we use $\lambda_a[1+T_a(t)]\geq V(t)$ in the input term and $(1-t)^2/V(t)=V(t)/t^2$ in the output term.
Reducing the coefficient of $1-\psi_a^2$ from $2$ to $3/2$ then gives
\begin{equation*}
    2d_aG_a(t)\geq 2d_a^2[1+T_a(t)]+\hat\psi_a^\vee T_a(t)^2
    +\frac{3(\hat\psi_a^\vee)^2V(t)}{2\lambda_a w_a}
    \left[1-\psi_a^2+w_a^2\left(\frac{\phi_j^2}{t^2}-1\right)\right].
\end{equation*}
By Eq.~\eqref{eq:reference_trace_share}, the expression in brackets equals $2\lambda_a w_a d_a$.
Dividing by $2d_a$ gives the same variance term as in Eq.~\eqref{eq:output_variance_share}.
Since $(\hat\psi_a^\vee)^2y=\hat\psi_a^\vee\hat\phi_q\leq\hat\phi_q$, the two bounds read
\begin{equation}
    \begin{aligned}
        E-d_a &\leq \frac{3}{2}(\hat\psi_a^\vee)^2V(t)
            +\hat\phi_q T_a(t)-d_a(\hat\phi_q-d_a)^2,\\
        G_a(t)-d_a &\geq \frac{3}{2}(\hat\psi_a^\vee)^2V(t)
            +d_a T_a(t)+\frac{\hat\psi_a^\vee}{2d_a}T_a(t)^2.
    \end{aligned}
    \label{eq:variance_pair}
\end{equation}
Subtracting the upper bound from the lower bound in Eq.~\eqref{eq:variance_pair} cancels the variance term.
Completing the square and using $\hat\psi_a^\vee>1/2$ gives
\begin{equation*}
    4d_a[G_a(t)-E]
    \geq [2d_a(\hat\phi_q-d_a)-T_a(t)]^2
    +(2\hat\psi_a^\vee-1)T_a(t)^2\geq0.
\end{equation*}
Thus $E\leq\delta_a/\lambda_a^2$ by Eq.~\eqref{eq:variance_diagonal_squares}.
Together with the case $E\leq d_a$, this proves for every transition
\begin{equation}
    \omega_{bp}K\leq1+\delta_a.
    \label{eq:reference_weighted_transition}
\end{equation}

\subsection{Removing the weight by a convex combination}\label{sec:reference_affine}

Now take $a\ne b$ with $\hat\psi_a\geq\hat\psi_b$.
The ratio of the two input amplitudes fixes the convex weights,
\begin{equation*}
    \theta\coloneqq\frac{\hat\psi_b}{\hat\psi_a}\in(0,1],\qquad
    w_b=\theta w_a+1-\theta,\qquad \lambda_b=\theta\lambda_a.
\end{equation*}
Convexity gives $\omega_{aq}^{-1/2}\leq w_a+\lambda_a y_q^{-1/2}$.
Completing the square in $z-w_a/\sqrt{\omega_{bp}}$ in Eq.~\eqref{eq:kernel_first_square} and using Eq.~\eqref{eq:reference_weighted_transition} give the two bounds
\begin{equation*}
    \frac{K}{w_a}\leq\frac{w_a}{\omega_{bp}}+\frac{2\lambda_a z}{w_a\sqrt{y_q\omega_{bp}}},
    \qquad
    \frac{K}{1+\delta_a}\leq\frac{1}{\omega_{bp}}.
\end{equation*}
The ratio $z^2/y_q$ is independent of $q$.
Using Eq.~\eqref{eq:diagonal_scale}, $s_a<1$ and $w_a\leq w_b$ gives
\begin{equation*}
    \frac{\lambda_b z^2}{w_a^2 y_q}
    =w_a s_a^2\frac{(1-\alpha)\hat\phi_p}{\alpha}
    <w_b\frac{(1-\alpha)\hat\phi_p}{\alpha}=\omega_{bp}-w_b.
\end{equation*}
Taking the convex combination restores the constant part $w_b$ of $\omega_{bp}$.
The inequality $2x\leq1+x^2$ then restores the part proportional to $\hat\phi_p$,
\begin{equation}
    \theta\frac{K}{w_a}+(1-\theta)\frac{K}{1+\delta_a}
    \leq\frac{w_b}{\omega_{bp}}+\frac{2\lambda_b z}{w_a\sqrt{y_q\omega_{bp}}}
    \leq\frac{w_b+\lambda_b z^2/(w_a^2 y_q)}{\omega_{bp}}+\lambda_b
    <1+\lambda_b.
    \label{eq:reference_affine_combination}
\end{equation}
Dividing by the positive coefficient of $K$ and using $w_a+\lambda_b\leq1$ gives
\begin{equation*}
    K<\frac{w_a(1+\lambda_b)(1+\delta_a)}{w_a+\lambda_b+\theta\delta_a}
    \leq(1+\delta_a)\left(1-\frac{\lambda_a\lambda_b}{w_a+\lambda_b}\right)
    \leq(1+\delta_a)(1-\lambda_a\lambda_b)<1-\lambda_a\lambda_b+\delta_a.
\end{equation*}
This proves Proposition~\ref{prop:app_transition_bound}.

\end{document}